\documentclass[manuscript,screen,nonacm]{acmart}

\usepackage{amsthm}
\usepackage{tikz}
\usetikzlibrary{arrows.meta,shapes.geometric,decorations.pathreplacing}
\usepackage{placeins}
\usepackage{graphicx}

\begin{document}

\title[Circumstance or Effort?]{Circumstance or Effort? Fairness Auditing Under Declared Worldviews}

\author{Irene C. E. van Blerck}
\authornote{Corresponding author.}
\orcid{0009-0001-0378-8847}
\email{Irene.vanBlerck@student.uantwerpen.be}
\affiliation{%
  \institution{University of Antwerp}
  \city{Antwerp}
  \country{Belgium}
}
\email{blerck.i@buas.nl}
\affiliation{%
  \institution{Breda University of Applied Sciences}
  \city{Breda}
  \country{The Netherlands}
}

\author{Marco Favier}
\orcid{0000-0003-4676-5896}
\email{Marco.Favier@uantwerpen.be}
\affiliation{%
  \institution{University of Antwerp}
  \city{Antwerp}
  \country{Belgium}
}

\author{Toon Calders}
\orcid{0000-0002-4943-6978}
\email{Toon.Calders@uantwerpen.be}
\affiliation{%
  \institution{University of Antwerp}
  \city{Antwerp}
  \country{Belgium}
}

\renewcommand{\shortauthors}{van Blerck et al.}

\begin{abstract}
Every fairness audit of a high-stakes decision rests on a judgment, declared or not, about which attributes count as a person's own and which as circumstance. A test score, a credential, or a credit history records both. Theories of equality of opportunity disagree about how to treat such attributes, and in practice the choice is buried in modelling assumptions which a reader cannot easily contest. In contrast, we propose a new audit protocol in which the boundary between the two is an explicit parameter, declared in advance and released with the verdict. 
The auditor declares which attributes count as circumstance, which as legitimate grounds for selection, and which as a mix of the two. A declared rule then compares outcomes across the groups so defined, for example by asking whether people from an advantaged background fare better without a qualification than people from a disadvantaged background do with it.
The verdict is transparent about its limitations: it reports, alongside its outcome, the gaps too small for the data to detect, the comparisons the data cannot make, and the alternative declarations under which it would differ. 
Unlike causal fairness approaches that treat the protected attribute as the treatment, the audit treats the qualification as the treatment and uses the protected attribute only to define the groups it compares. 
We demonstrate the protocol on synthetic data with known truth, a factorial survey, and census microdata, three data sets chosen to exercise different components of the protocol. In each setting, a reader who disagrees with the declaration can see exactly where their disagreement would change the outcome of the audit.
\end{abstract}


\maketitle

\section{Introduction}
\label{sec:introduction}

Decision procedures, whether algorithmic or human, determine who obtains employment, credit, and healthcare \cite{acikgoz2020justice}, and can reproduce and amplify social inequalities \cite{barocas2023fairness}. Hiring is a prominent case, because it allocates access to employment and increasingly relies on algorithmic screening. The EU AI Act accordingly classifies AI systems used in recruitment and selection as high-risk \cite{euregulation20241689}. Under EU anti-discrimination law, once a claimant establishes facts from which direct or indirect discrimination may be presumed, the respondent, typically the employer, must prove that there has been no breach of equal treatment \cite{eudirective200043, eudirective200654}. An employer who must justify a disparity therefore needs a notion of fairness that is explicit enough to be defended and specific enough to be contested.

Providing such a justification is difficult, because many of the attributes on which hiring decisions rest record both effort and circumstance. Effort is what applicants achieve through their own choices, and circumstances are the conditions they did not choose. For instance, a credential earned abroad or a working command of the host-country language reflects an accomplishment but also where the applicant was born and what opportunities were available there. Similarly, an employee referral may signal initiative, but also access to an unevenly distributed network. A decision that rewards such attributes may reward effort, circumstance, or a combination that cannot be separated by examining the attribute in isolation.

This dual character is where theories of equality of opportunity divide. The formal view, captured in the phrase ``careers open to talents'' \cite{arneson2015equality}, requires only that qualifications be rewarded without regard to group membership. Under this view, two applicants with equal relevant work experience should receive equal treatment regardless of origin. The substantive view, in contrast, treats such qualifications as themselves shaped by the circumstances the applicant was born into \cite{roemer1998equality, arneson2015equality}, so that equal treatment at equal work experience leaves earlier inequalities intact. Applied to the same hiring decision, the two views can reach opposite verdicts. Which verdict follows depends on where the boundary between effort and circumstance is drawn. In most empirical audits, that boundary is drawn implicitly, through the variables an analyst has chosen to adjust for.

Once the boundary is given, causal inference supplies the tools for the comparison. It asks how an outcome would have differed had a specified attribute taken a different value, with other attributes held constant. 
In our running example, that attribute is relevant work experience, and the question is whether recruiters reward the same qualification equally across origins. 
In deployed settings the decisions are usually observational, recorded without the researcher influencing who has which attributes. Applicants who hold the qualification may then differ from those who do not in other ways that also affect the outcome, so a raw comparison mixes the effect of the qualification with these differences. \emph{Matching} addresses this by pairing each applicant who holds the qualification with applicants who lack it but agree on a chosen set of attributes, so that within each pair the qualification is the only recorded difference \cite{rosenbaum1983central, rosenbaum1989optimal, zubizarreta2012using}. It removes differences only in the attributes it matches on, not in unrecorded ones, so the comparison is only as good as the choice of those attributes. In randomised experiments, such as correspondence audits, which send employers fictitious applications, and factorial surveys, which ask recruiters to rate constructed applicant profiles, matching is not needed, because the researcher assigns the qualification independently of the other attributes \cite{bertrand2004emily}.
Neither observational data nor randomised trials, however, tell the auditor on which attributes compared applicants must agree, and this is the question the two views answer differently.

Existing fairness audits typically settle this choice by convention, for example by requiring equal error rates across groups or by requiring that an applicant's predicted outcome be the same under a counterfactual change of group membership \cite{kusner2017counterfactual}. Others compare several candidate choices and report the spread rather than a verdict. Path-based causal fairness makes the choice explicit by designating particular pathways on a causal diagram (a graph of which attributes affect which) as unfair \cite{chiappa2019path}. In a similar spirit, our paper makes the choice an explicit, declared parameter of the audit, set attribute by attribute rather than path by path.

The auditor assigns each attribute to one of three classes, and we call the resulting assignment a \emph{worldview}. A \emph{circumstance} attribute, such as country of origin, is one whose influence on outcomes the auditor declares illegitimate. Circumstances define the \emph{types} of applicants compared, that is, groups who share the same circumstances. A \emph{mixed} attribute, such as host-country language proficiency, is one on which reasonable opinions disagree. Compared applicants must agree on it within a tolerance that says how similar they must be before they count as equally placed. An \emph{agency} attribute, such as an employee referral, is one the worldview accepts as a legitimate ground for selection. Compared applicants need not agree on it.

Instead, it is balanced, so that the compared types are given the same mix of it. Unlike counterfactual and path-based causal fairness, which treat the protected attribute as the treatment and ask how an outcome would change had it been different \cite{kusner2017counterfactual, chiappa2019path}, the audit treats the qualification as the treatment and uses the protected attribute only to define the groups it compares \cite{vanderweele2014causal}.

From this assignment, the audit computes a verdict. It offers four aggregation rules, each a different reading of equality of opportunity, and reports the equal-qualification gap alongside them. The rule we study most closely, a \emph{dominance check}, asks whether applicants from an advantaged origin without the relevant work experience still fare better than applicants from a disadvantaged origin with it, with the agency attributes balanced as above. 
Alongside the verdict, the audit reports three further findings. The first is the \emph{detectable gap}, the smallest gap the data could have detected, so that a verdict of no gap is not read as evidence of equality. The second is the set of comparisons the data cannot make because too few applicants share a type. The third is a \emph{challenger's frontier}. A challenger is anyone who disputes the declaration, and the frontier reports for each verdict the smallest change to the declaration that would reverse it, such as a tighter tolerance or an attribute reassigned between classes. 
Together these elements turn an otherwise opaque modelling choice into a declared position that another party can accept, contest, or audit under their own assumptions.

Our contribution is this audit protocol. 
Each audit declares its worldview and reports a verdict (declared, ruled out, inconclusive, or not identified) together with the three findings above. To show what the protocol delivers and where it cannot reach a verdict, we apply it to three data sets (Appendix Table~\ref{tab:components}). They were chosen to exercise different components rather than to audit any decision procedure.

The first is synthetic data with known truth, the second a cross-national factorial survey in which recruiters evaluate applicant profiles with systematically varied attributes, and the third census microdata, that is, individual-level census records. The demonstrations show four things: when the audit returns a verdict, as the inconclusive one in the census; when it reports that a design does not support one and why, as for the survey's balanced gaps; when a declared gap cannot be attributed to the audited attribute; and how a challenger's re-declaration can surface a gap that the original worldview would have hidden.

\section{Related Work}
\label{sec:related}

The audit protocol that we develop draws on three streams in the research literature (Appendix Table~\ref{tab:related} compares their components). First, \emph{Equality of opportunity} (EOP), in the sense of political philosophy and economics rather than the error-rate criterion of the same name in machine learning \cite{hardt2016equality}, supplies the rules that turn comparisons between groups into a verdict. Second, \emph{Algorithmic and causal fairness} supply the step in which a normative position is declared. And third, \emph{Matching and empirical audits} supply the estimation.
The audit joins the three. The auditor declares which attributes count as circumstance and which as agency, requires compared units to agree, within a declared tolerance, on attributes that reflect both, compares the resulting groups with rules from equality of opportunity, and reports the comparisons the data cannot support.
The paragraphs below describe what each literature provides and what it leaves to be declared.

\paragraph{Equality of opportunity.} Equality of opportunity is the principle that prospects should depend on a person's own efforts and not on circumstances beyond their control, and philosophers disagree about which inequalities a person can be held responsible for \cite{arneson2015equality}. Formal equality of opportunity asks only that positions be open to all and filled on qualifications \cite{arneson2015equality, Nozick1974anarchy}, whereas fair equality of opportunity and luck egalitarianism ask more \cite{rawls1971theory, dworkin1981equality, arneson1989equality, cohen1989currency}. 

\citet{roemer1998equality} made these ideas measurable by partitioning the population into types, and \citet{vandegaer1993} proposed the min-of-means criterion that one of our rules adopts. \citet{lefranc2009equality} compare outcome distributions at equal effort, whereas our dominance check asks whether the qualification offsets the circumstance. The list of circumstances remains contestable, since skills, credentials, and referrals are shaped by family background \cite{heckman2014economics, lin2001social, chetty2022social1}, and law contests which attributes may ground a difference in treatment \cite{fredman2016substantive, adamsprassl2023directly, weerts2023algorithmic, wachter2021fairness}.

\paragraph{Algorithmic and causal fairness.} Algorithmic fairness asks whether decisions made or supported by data-driven systems treat groups of people equitably, usually by requiring a statistical criterion, such as equal selection rates or equal error rates, to hold across groups defined by a protected attribute \cite{barocas2023fairness}. These group fairness criteria cannot in general be satisfied together \cite{hardt2016equality, chouldechova2017fair, kleinberg2017inherent}. The choice between them therefore rests on assumptions about how the data relate to the qualities a decision should reflect. \citet{friedler2021impossibility} call these assumptions worldviews, a term we use in a narrower sense (Section~\ref{sec:normative}), and \citet{binns2018fairness}, \citet{mitchell2021algorithmic}, and \citet{green2022escaping} trace their grounding in political philosophy. Two approaches come closest: declared splits between arbitrary and accountable features \cite{heidari2019moral, loi2024fair, kasy2021fairness}, and causal fairness, which declares the legitimate paths in a causal diagram \cite{kusner2017counterfactual, chiappa2019path, plecko2024causal}. However, none lets the auditor declare how closely two people must agree on an attribute, and most require a causal model whose counterfactuals on social categories have been questioned \cite{kohlerhausmann2019eddie, nilforoshan2022causal}. Our audit needs no causal diagram and does not intervene on protected attributes \cite{vanderweele2014causal}. It is closest to stage-specific and gap-closing estimands \cite{gaebler2022causal, lundberg2024gap} and to the concern that conditioning on qualifications can hide systemic discrimination \cite{bohren2022systemic}.

\paragraph{Matching, situation testing, and empirical audits.} Empirical audits of discrimination compare the outcomes of people who are alike except in the attribute under study. Experiments create such people by design, and matching finds them in observational data by pairing units that agree on chosen attributes \cite{rosenbaum1983central}. Correspondence studies and factorial surveys have documented hiring discrimination \cite{bertrand2004emily, quillian2017meta, lippens2023state, pager2003mark}, and \citet{pager2003mark} drew informally the comparison that our dominance check makes precise. Yet neither these studies nor situation testing, matching decompositions, or adjustment-based decompositions say on which attributes compared units must agree. All settle the set by default, by causal structure, or as a binary split (Appendix~\ref{app:related} reviews them). Our estimation step uses the bins of coarsened exact matching \cite{iacus2012causal} with a caliper, a maximum difference on an attribute within which two units still count as a match, and it balances agency attributes instead of matching on them, and reports the units for which no comparison exists. Audit practice lacks agreed standards, and fairness conclusions often depend on unreported analytic choices \cite{raji2020closing, costanzachock2022audits}. Sensitivity and multiverse analysis respond by reporting how far a conclusion depends on such choices \cite{cinelli2020making, steegen2016multiverse}.

\section{The Audit Protocol}
\label{sec:methodology}

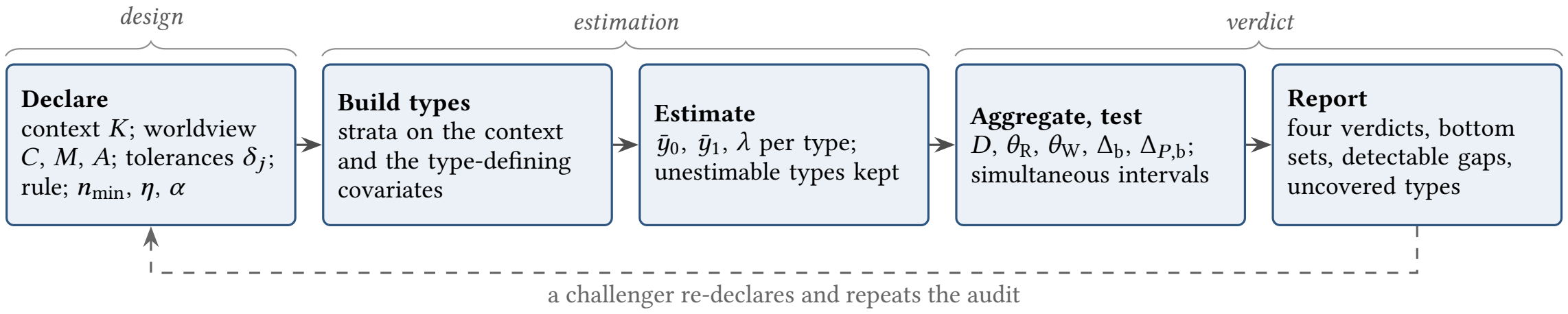
\begin{figure}[!htb]
\centering
\begin{tikzpicture}[>={Stealth[length=2mm]}, semithick, font=\footnotesize, draw=black!75,
  procbox/.style={draw=ACMDarkBlue!70!black, fill=ACMDarkBlue!5, rounded corners=2pt, align=left, text width=2.5cm, execute at begin node={\hyphenpenalty=10000\exhyphenpenalty=10000}, minimum height=1.55cm, inner sep=4pt, anchor=north west},
  phase/.style={font=\footnotesize\itshape, text=black!65},
  brace/.style={decorate, decoration={brace, amplitude=4pt, raise=2pt}, draw=black!45, thin}]
  \node[procbox] (dec) at (0, 0) {\textbf{Declare}\\ context $K$; worldview $C$, $M$, $A$; tolerances $\delta_j$; rule; $n_{\min}$, $\eta$, $\alpha$};
  \node[procbox] (typ) at (3.05, 0) {\textbf{Build types}\\ strata on the context and the type-defining covariates};
  \node[procbox] (est) at (6.1, 0) {\textbf{Estimate}\\ $\bar{y}_0$, $\bar{y}_1$, $\lambda$ per type; unestimable types kept};
  \node[procbox] (agg) at (9.15, 0) {\textbf{Aggregate, test}\\ $D$, $\theta_{\mathrm{R}}$, $\theta_{\mathrm{W}}$, $\Delta_{\mathrm{b}}$, $\Delta_{P,\mathrm{b}}$; simultaneous intervals};
  \node[procbox] (rep) at (12.2, 0) {\textbf{Report}\\ four verdicts, bottom sets, detectable gaps, uncovered types};
  \foreach \a/\b in {dec/typ, typ/est, est/agg, agg/rep} \draw[->, black!70] (\a.east) -- (\b.west);
  \draw[->, dashed, black!60] (rep.south) -- ++(0, -0.45) -| node[pos=0.25, below, font=\footnotesize] {a challenger re-declares and repeats the audit} (dec.south);
  \draw[brace] (dec.north west) -- node[phase, above=6pt] {design} (dec.north east);
  \draw[brace] (typ.north west) -- node[phase, above=6pt] {estimation} (est.north east);
  \draw[brace] (agg.north west) -- node[phase, above=6pt] {verdict} (rep.north east);
\end{tikzpicture}
\Description{Flow diagram with five boxes from left to right: declare (the context, the worldview, which assigns covariates to circumstance, mixed, and agency, tolerances, the aggregation rule, and the test settings), build types (strata on the context and the type-defining covariates), estimate (baseline, treated rate, and return per type, with unestimable types kept), aggregate and test (dispersion, the least-rewarded and maximin rules, and the balanced dominance gaps with simultaneous intervals), and report (the four verdicts, bottom sets, detectable gaps, and uncovered types). Labels above group the boxes into design, estimation, and verdict phases. A dashed arrow runs from report back to declare, labelled: a challenger re-declares and repeats the audit.}
\caption{Overview of the audit. In an application, every declaration in the first box is registered before estimation and released with the verdict, so that a challenger can repeat the audit under a different declaration (Section~\ref{sec:protocol}).}
\label{fig:overview}
\end{figure}

An audit proceeds in three phases (Figure~\ref{fig:overview}). Following the causal-inference literature, we call each case a \emph{unit} and its recorded attributes its \emph{covariates}. In the design phase, the auditor assigns each covariate to circumstance, mixed, or agency (Section~\ref{sec:normative}), declares how closely compared units must agree on each mixed covariate (Section~\ref{sec:types}), and selects an aggregation rule (Section~\ref{sec:aggregation}).

In the estimation phase, units with and without the qualification, called treated and control units, are compared within each type (Section~\ref{sec:estimation}). In the verdict phase, the rule is applied and its result is reported together with every declaration it rests on (Section~\ref{sec:protocol}).

\subsection{Setting, Notation, and Running Example}
\label{sec:notation}

The audit takes as input $n$ units. Each unit $i$ is described by three quantities. The treatment $T_i \in \{0,1\}$ is the qualification whose reward the audit evaluates. The outcome $Y_i$ is the decision the unit received. The pre-treatment covariates $X_i = (X_{i1}, \dots, X_{id})$, with $X_{ij} \in \mathcal{X}_j$ for $j \in \mathcal{J} = \{1,\dots,d\}$, are attributes determined before the qualification is assigned. For a set of indices $H \subseteq \mathcal{J}$, we write $X_{iH} = (X_{ij})_{j \in H}$ for the vector of the corresponding covariates, $\mathcal{X}_H = \prod_{j \in H} \mathcal{X}_j$ for its range, and $x_H$ for a value in $\mathcal{X}_H$. The units with $T_i = 1$ and $T_i = 0$ form the two groups of the comparison, called \emph{arms} as in a clinical trial: the treated arm and the control arm. Some covariates describe the setting in which a decision is made, such as the national labour market. Their indices form the context set $K \subseteq \mathcal{J}$, and $X_{iK}$ denotes the context of unit $i$. Under every worldview, units in different contexts are never compared, but the audit is not run separately in each: the verdict and its intervals cover all contexts at once. Which settings count as comparable is itself a declaration, registered with the worldview and open to challenge, since in the census dropping age from the context changes a verdict (Section~\ref{sec:census}).

Throughout the paper, we illustrate the protocol with one running example, a hypothetical hiring audit based on the factorial survey of recruiters analysed in Section~\ref{sec:survey}. In this example, a unit is one recruiter's assessment of one applicant, $T_i$ indicates that the applicant's work experience is relevant to the job, and the outcome is whether the recruiter would invite the applicant to an interview.

The rules below are stated for a binary outcome.\footnote{A graded outcome, such as a stated likelihood of invitation $R_i$ from 0 to 10, is first made binary at a declared threshold $c$, with $Y_i = \mathbf{1}\{R_i \ge c\}$.} The audit asks how a qualification is rewarded, not whether holding it reflects effort, although holding it is itself shaped by circumstance (Appendix~\ref{app:limitations}). Its effect is therefore the return to a qualification, the value a recruiter attaches to relevant experience, rather than a reward to effort in Roemer's sense, and the audit asks whether this return is the same across circumstance types.

To define the return, we use the potential-outcomes framework \cite{splawa1990application, rubin1974estimating, holland1986statistics}, in which each unit has two potential outcomes, $Y_i(1)$ if it holds the qualification and $Y_i(0)$ if it does not. Only one of them is observed, $Y_i = Y_i(T_i)$, so the individual effect $\tau_i = Y_i(1) - Y_i(0)$ cannot be recovered from the data. Table~\ref{tab:example} shows six hypothetical profiles with both potential outcomes. Olena and Iryna, who differ only in whether they live with a partner, are both observed as not invited, yet the qualification would lower Olena's outcome ($\tau_1 = -1$) and raise Iryna's ($\tau_2 = +1$). Lukas would be invited in either arm. Because individual effects are unobserved and can even differ in sign, the audit compares groups of comparable units rather than individuals.

\begin{table*}[t]
\centering
\small
\setlength{\tabcolsep}{4pt}
\renewcommand{\arraystretch}{1.1}
\begin{tabular}{@{}rl ccccccc cc cc c@{}}
\toprule
 & & \multicolumn{7}{c}{Applicant attributes} & \multicolumn{2}{c}{Potential outcomes} & \multicolumn{2}{c}{Observed} & \\
\cmidrule(lr){3-9} \cmidrule(lr){10-11} \cmidrule(lr){12-13}
$i$ & Name & Sex & Origin & Cred. & Lang. & Child & Partner & Ref. & $Y_i(0)$ & $Y_i(1)$ & $T_i$ & $Y_i$ & $\tau_i$ \\
\midrule
1 & Olena  & W & Ukrainian & abroad & B2 & no  & alone   & direct   & 1 & 0 & 1 & 0 & $-1$ \\
2 & Iryna  & W & Ukrainian & abroad & B2 & no  & partner & direct   & 0 & 1 & 0 & 0 & $\phantom{-}1$ \\
3 & Oksana  & W & Ukrainian & abroad & C2 & no  & alone   & direct   & 0 & 0 & 1 & 0 & $\phantom{-}0$ \\
4 & Kateryna   & W & Ukrainian & host   & C2 & no  & alone   & direct   & 0 & 0 & 0 & 0 & $\phantom{-}0$ \\
5 & Nataliya & W & Ukrainian & abroad & B2 & yes & alone   & referred & 0 & 0 & 0 & 0 & $\phantom{-}0$ \\
6 & Lukas  & M & German & host   & C2 & no  & alone   & direct   & 1 & 1 & 1 & 1 & $\phantom{-}0$ \\
\bottomrule
\end{tabular}
\caption{Six hypothetical applicants of the running example, shown with complete potential outcomes and individual effects $\tau_i = Y_i(1) - Y_i(0)$. Cred.\ denotes the country where the credential was earned, Lang.\ the host-country language level, and Ref.\ whether the application was referred by an employee. In observed data, only the outcome that matches $T_i$ is available, and the other is counterfactual, the outcome the unit would have had with the opposite value of the treatment.}
\label{tab:example}
\end{table*}

\subsection{Circumstance, Mixed, and Agency Covariates}
\label{sec:normative}

Comparing groups requires deciding which differences between units may remain within a group and which its members must share. Consider Olena and Lukas in Table~\ref{tab:example}. Both list relevant work experience, yet Lukas is invited and Olena is not. They also differ in sex, origin, the country of their credential, and their language level. Neither applicant can be held responsible for their sex or origin, whereas the credential and the language level are achievements that also reflect where each applicant grew up. Whether the gap between them is unfair depends on how these differences are read, a judgment about responsibility that the data cannot settle and that the framework requires the auditor to state by assigning each covariate to one of three classes:
\begin{itemize}
\item Circumstance covariates, such as sex and origin, are factors for which a unit cannot reasonably be held responsible. They include the protected attributes, and both formal and substantive views of equality of opportunity treat outcome gaps attributable to them as illegitimate. 
\item Agency covariates are those on which selection may legitimately rest. The substantive view accepts them because they reflect the unit's own effort \cite{10.1257/jel.20151206}, and the formal view because careers are open to talents whether or not talents are deserved \cite{Nozick1974anarchy}. We therefore use \emph{agency} for this class under both readings, reserve \emph{effort} for the philosophical notion that the substantive reading attaches to it, and use \emph{qualification} for the treatment. 
\item Mixed covariates, such as language proficiency, record both effort and circumstance \cite{heckman2014economics}, and they are the covariates on which the two views disagree. 
\end{itemize}
We call an assignment of every covariate to these classes a \emph{worldview}.

Each class enters the comparison differently. Compared units must agree exactly on every circumstance covariate. They must agree on a mixed covariate only up to a declared tolerance $\delta_j \ge 0$, the difference below which two units count as equally placed on covariate $j$ and differences are treated like agency, so that at $\delta_j = 0$ a mixed covariate behaves exactly like a circumstance. Groups of units that agree in this way form the \emph{types} of the audit, the groups within which the return to the qualification is estimated and between which outcomes are compared (Section~\ref{sec:types} gives the construction). Agency covariates do not define types. When two types are compared, the audit instead balances them, comparing them at a common distribution of the agency covariates so that neither is favoured by holding more of what the worldview accepts (Section~\ref{sec:aggregation}).

\begin{definition}[Worldview]
\label{def:worldview}

A worldview assigns each covariate $j \in \mathcal{J} \setminus K$ to exactly one of three classes, circumstance $C$, mixed $M$, or agency $A$. Every covariate in $M$ is also assigned a tolerance $\delta_j$. A worldview induces the background set $F = C \cup M$, the covariates on which compared units must agree, exactly for a circumstance and within $\delta_j$ for a mixed covariate. 
\end{definition}

The classes determine which gaps a worldview condemns. A gap between units that agree on every recorded covariate except a circumstance is condemned under both views, because neither reads such a difference as effort. It approximates the comparison that the legal definition of direct discrimination draws, between persons in a comparable situation, although whether a given gap amounts to discrimination is for a court to decide (Section~\ref{sec:discussion}). The views part on a gap that arises because a circumstance shapes a mixed covariate that is then rewarded. Suppose Ukrainian applicants are invited less often because they more often hold a B2 rather than C2 language certificate. The formal view reads language as agency and balances it, so no gap remains, whereas the substantive view condemns the gap. Such a gap is the kind of evidence weighed under indirect-discrimination doctrine, which concerns an apparently neutral provision, criterion, or practice, such as a language requirement, that puts a protected group at a particular disadvantage. A court may, however, treat a criterion inextricably linked to origin as direct discrimination \cite{cjeu2015chez, adamsprassl2023directly}. The audited protected attribute $P$ must lie in $C$ for its gaps to speak to discrimination on that ground, whereas other protected attributes may be placed as the auditor chooses.

This paper uses two stipulated worldviews as examples, inspired by formal \cite{arneson2015equality, 10.1257/jel.20151206} and substantive \cite{roemer1998equality} equality of opportunity. They agree on the circumstances and differ in which of the remaining covariates are mixed. The worldview and the aggregation rule are independent declarations, so either worldview can be combined with any rule. Restricted to the dimensions of Table~\ref{tab:example}, two admissible worldviews are, for instance
\begin{align*}
    \text{formal:} \quad & C = \{\text{sex}, \text{origin}\}, \quad M = \emptyset, \quad A = \{\text{credential country}, \text{language}, \text{child}, \text{referral}, \text{partnership}\}, \\
    \text{substantive:} \quad & C = \{\text{sex}, \text{origin}\}, \quad M = \{\text{credential country}, \text{language}, \text{child}\}, \quad A = \{\text{partnership}, \text{referral}\}.
\end{align*}
Under the formal worldview, Olena's foreign credential and B2 level are legitimate grounds for selection, so they are balanced rather than used to define types. Under the substantive worldview they define types, and Olena's return is estimated only against applicants who share her credential country and language level. The formal reading of credential country is the most contestable, because a credential lies close to origin and balancing on such a near-proxy can hide a gap that runs through it \cite{ayres2005three, bohren2022systemic}, so a challenger who disagrees can declare it mixed. The formal worldview places in $C$ only the protected grounds the data record and every other attribute in $A$, which is why parenthood and partnership are agency there, a reading Appendix~\ref{app:moreresults} contests. Referral has a variant that places it in $M$ (Section~\ref{sec:empsetup}).

\subsection{Types and Tolerances}
\label{sec:types}

A worldview places each covariate in or out of $F$, but it does not say how closely compared units must agree on a mixed covariate. The auditor declares this through a role, type-defining or matched, and a tolerance $\delta_j$ for each. A type-defining covariate enters the type itself, through a declared partition into blocks whose members lie within $\delta_j$ of one another. The blocks, not the tolerance, define the types, because closeness is not transitive. A matched covariate need not define types, and a treated and a control unit within a type are compared only if they lie within $\delta_j$ of each other on it (Section~\ref{sec:estimation}). Its tolerance applies to each compared pair and defines no groups. Circumstance covariates are always type-defining at $\delta_j = 0$ (Appendices~\ref{app:types} and~\ref{app:caliper}).

\begin{definition}[Type]
\label{def:type}
Let $F_{\mathrm{type}} \subseteq F$, with $C \subseteq F_{\mathrm{type}}$, be the type-defining covariates. A \emph{type partition} $\Theta$, also called the \emph{grid} of the declaration, is a declared partition of $\mathcal{X}_K \times \mathcal{X}_{F_{\mathrm{type}}}$ such that any two values $x$ and $x'$ in one block agree on the context and on every circumstance and lie within the tolerances, that is, $x_K = x'_K$, $x_C = x'_C$, and $|x_j - x'_j| \le \delta_j$ for every $j \in F_{\mathrm{type}} \cap M$. A type $\theta \in \Theta$ is a block of this partition, and the type of unit $i$ is the block $S_i$ that contains $(X_{iK}, X_{iF_{\mathrm{type}}})$. Units $i$ and $k$ are of the same type if $S_i = S_k$. 
\end{definition}

Under the substantive worldview, language is a type-defining mixed covariate. At zero tolerance, Oksana (C2) falls in a different type from Olena and Iryna (B2), whereas a declared block that pools B2 and C2 places all three in one type.

The tolerance places a mixed covariate on the spectrum between circumstance and agency. A mixed covariate is treated as circumstance above its tolerance and like agency within it, as variation the applicant may be responsible for, although within-tolerance differences are not balanced across types, because the blocks already keep compared units close on them. A partition that bins each covariate separately is the coarsening of coarsened exact matching \cite{iacus2012causal}. The tolerance is declared from knowledge of the covariate, not from the power of the data, and it is a deliberate simplification. It does not measure how far a covariate is the applicant's own but turns that judgment into a reported parameter that anyone who disagrees can move (Appendix~\ref{app:types}).

\subsection{Estimation}
\label{sec:estimation}

Once the types are defined, the audit estimates within each type the return to the qualification of Section~\ref{sec:notation}, how much holding it changes the outcome. Within a type, a treated and a control unit are compared only if they also agree on the matched covariates $F_{\mathrm{match}} \subseteq F$, each within its tolerance (Appendix~\ref{app:types}). A covariate may be both, defining types through the partition and matched on its exact value within a type. The admissible pairs in type $\theta$ are
\begin{equation}
E_\theta = \big\{ (i,k) : S_i = S_k = \theta,\ T_i = 1,\ T_k = 0,\ |X_{ij} - X_{kj}| \le \delta_j\ \ \forall j \in F_{\mathrm{match}} \big\}.
\label{eq:caliper}
\end{equation}
The units that enter these comparisons form the matched population, indicated by $a_i \in \{0,1\}$, and every quantity below is estimated from its arm means. In the \emph{exact case} ($F_{\mathrm{match}} = \emptyset$), every treated--control pair within a type is admissible, the matched population is the whole type, and the estimator is the within-type difference in means. In the \emph{caliper case} ($F_{\mathrm{match}} \neq \emptyset$), meant for finely graded covariates such as test scores, the audit selects among the admissible pairs a one-to-one matching that keeps as many pairs as possible (Appendix~\ref{app:caliper}). In both cases a type with $E_\theta = \emptyset$ is reported as unestimable rather than dropped, since dropping it would change the quantity being estimated \cite{crump2009dealing} and such types are often the most disadvantaged \cite{wang2022towards}.

\begin{definition}[Within-type return]
\label{def:return}
For an estimable type $\theta$, let $\bar{y}_t(\theta) = \mathbb{E}[Y_i \mid S_i = \theta,\, T_i = t,\, a_i = 1]$ for $t \in \{0,1\}$. The within-type return is
\begin{equation}
    \lambda(\theta) = \bar{y}_1(\theta) - \bar{y}_0(\theta),
    \label{eq:lambda}
\end{equation}
and $\bar{y}_0(\theta)$ is the baseline prospect of the type, the outcome rate of its untreated members.
\end{definition}

The within-type return need not equal the causal effect of the qualification. It decomposes as
\begin{equation}
    \lambda(\theta) = \underbrace{\mathbb{E}[\tau_i \mid S_i = \theta,\, T_i = 1,\, a_i = 1]}_{\text{within-type ATT}} + \underbrace{b(\theta)}_{\text{selection}},
    \label{eq:decomposition}
\end{equation}
where $b(\theta) = \mathbb{E}[Y_i(0) \mid S_i = \theta,\, T_i = 1,\, a_i = 1] - \mathbb{E}[Y_i(0) \mid S_i = \theta,\, T_i = 0,\, a_i = 1]$. The first term is the average effect of the qualification on the type's treated units, and the second, the selection term, is non-zero when units that hold the qualification also differ in other ways that affect the outcome.

The selection term vanishes if, within a type, holding the qualification is unrelated to the outcome a unit would have without it, the condition that treatment is ignorable given $F$ \cite{rosenbaum1983central}. Random assignment ensures this in expectation. In observational data the audit cannot assume it, for two reasons. Agency covariates are deliberately excluded from $F$, so treated and control units may differ on them, and unrecorded circumstances act as confounders, whose bias the audit does not bound \cite{cinelli2020making}. The audit therefore reports, for each agency covariate, its imbalance between the arms within types and declares its assumption about $b(\theta)$ (Appendix~\ref{app:synthetic}).

\subsection{Aggregation Rules and the Dominance Check}
\label{sec:aggregation}

An aggregation rule turns the type-level estimates of Section~\ref{sec:estimation} into a verdict. It operates on $\bar{y}_0(\theta)$, $\bar{y}_1(\theta)$, and $\lambda(\theta)$ over the eligible types $\theta \in \Theta$, those with at least $n_{\min}$ units in each arm, a registered minimum below which a type is not compared. This paper uses four rules, and the auditor declares one as primary: the dispersion of returns \eqref{eq:variance}, the least-rewarded type \eqref{eq:roemer}, the maximin floor \eqref{eq:maximin}, and the dominance check, whose gaps are \eqref{eq:dominance}--\eqref{eq:balancedP}. The audit also reports the equal-qualification gap, \eqref{eq:eqq} and \eqref{eq:eqqb}, alongside the rules rather than as a rule of its own. The dispersion of returns and the dominance check apply under both worldviews, which require equal returns between types in a context, so positive dispersion there signals a violation, though zero dispersion does not rule one out. The least-rewarded type and the maximin floor single out a disadvantaged type and are paired here with the substantive worldview, and a substantive auditor would give the maximin floor more weight.

\paragraph{Dispersion of returns.} With $w(\theta)$ the share of matched units in $\theta$ and $\bar{\lambda} = \sum_\theta w(\theta)\lambda(\theta)$,
\begin{equation}
    D = \sum_{\theta \in \Theta} w(\theta)\big(\lambda(\theta) - \bar{\lambda}\big)^2
    \label{eq:variance}
\end{equation}
measures how unequally the same qualification is rewarded across types, weighting each type by its share of matched units. Because types include the context, the audit also reports $D$ within context, with each return centred on its context's mean.

\paragraph{Least-rewarded type and maximin floor.} The two rules that single out one type are
\begin{align}
    \theta_{\mathrm{R}} &= \operatorname*{arg\,min}_{\theta \in \Theta} \lambda(\theta), \label{eq:roemer}\\
    \theta_{\mathrm{W}} &= \operatorname*{arg\,min}_{\theta \in \Theta} \bar{y}(\theta), \qquad \bar{y}(\theta) = \mathbb{E}[Y_i \mid S_i = \theta]. \label{eq:maximin}
\end{align}
The \emph{least-rewarded type} $\theta_{\mathrm{R}}$, inspired by \citet{roemer1998equality}, is the type whose qualification is rewarded least. The \emph{maximin floor} $\theta_{\mathrm{W}}$, the min-of-means criterion of \citet{vandegaer1993}, is the type with the lowest mean outcome over its actual mix of the qualification, so it counts unequal access to the qualification as part of a type's disadvantage. Where a design assigns the qualification, the auditor declares instead the floor at the untreated level, $\theta_{\mathrm{W}}^0$, with $\bar{y}_0$ in place of $\bar{y}$ (Appendix~\ref{app:minima}).

\paragraph{Dominance check across types.} None of the rules above detects that an advantaged type fares better without the treatment than a less advantaged type with it. Effort cannot be compared across types with different circumstances, because the types are built to compare it only within them, but outcomes share a common scale and can be compared. Estimable types within a context are ordered by baseline prospect if they differ in at least one circumstance, so that a gap between them is one between circumstances. We write $\theta \succ \theta'$ whenever $\bar{y}_0(\theta) - \bar{y}_0(\theta') > \eta$ for a registered margin $\eta$, the smallest gap the audit counts as meaningful, which also serves as the decision threshold (Section~\ref{sec:inference}). The worst-case gap is
\begin{equation}
    \Delta = \max_{\theta \succ \theta'}g(\theta, \theta'), \qquad g(\theta, \theta') = \bar{y}_0(\theta) - \bar{y}_1(\theta').
    \label{eq:dominance}
\end{equation}
A positive $\Delta$ means that an untreated unit of a more advantaged type fares better than a treated unit of a less advantaged one, so that the baseline gap $\bar{y}_0(\theta) - \bar{y}_0(\theta')$ exceeds the disadvantaged type's return $\lambda(\theta')$, since $\Delta$ is their difference at the selected pair. If the advantaged type's return is non-negative, $\Delta > 0$ implies $\bar{y}_1(\theta) \ge \bar{y}_0(\theta) > \bar{y}_1(\theta')$, so that the advantaged type also fares better at the same level of the qualification. Because the maximum runs over all pairs of types in a context, the pair may differ in several circumstances at once. To attribute dominance to the audited protected attribute $P$, the audit therefore also reports the attribute-specific gap, called the origin-specific gap below,
\begin{equation}
    \Delta_P = \max_{\theta \succ \theta',\ \theta \sim_{-P} \theta'}g(\theta, \theta'),
    \label{eq:dominanceP}
\end{equation}
where $\theta \sim_{-P} \theta'$ means that the two types differ in $P$ and agree on every other type-defining covariate.

\paragraph{Balancing agency covariates.} Because $\Delta$ and $\Delta_P$ compare whole types, the pair may also differ in the agency covariates of the declared worldview, on which selection may legitimately rest. The balanced gap removes this difference by comparing the two types at a common distribution of these covariates. Let $x_A \in \mathcal{X}_A$ index the cells of the agency covariates,  $\bar{y}_t(\theta, x_A)$ the arm-$t$ mean of type $\theta$ in cell $x_A$, and $n_\theta(x_A)$ the number of units of $\theta$ in cell $x_A$ in both arms, with total $n_\theta$. Suppose first that both types have units of both arms in every cell. Each cell is weighted by its share of the two types' units, $\pi(x_A) = \big(n_\theta(x_A) + n_{\theta'}(x_A)\big) / (n_\theta + n_{\theta'})$. Then
\begin{align}
    \Delta_{\mathrm{b}} &= \max_{\theta \succ \theta'} g_{\mathrm{b}}(\theta, \theta'), \qquad g_{\mathrm{b}}(\theta, \theta') = \sum_{x_A \in \mathcal{X}_A} \pi(x_A)\big(\bar{y}_0(\theta, x_A) - \bar{y}_1(\theta', x_A)\big), \label{eq:balanced}\\
    \Delta_{P,\mathrm{b}} &= \max_{\theta \succ \theta',\ \theta \sim_{-P} \theta'} g_{\mathrm{b}}(\theta, \theta'), \label{eq:balancedP}
\end{align}
with the ordering of \eqref{eq:dominance}. In data, the sum runs over the shared cells $\mathcal{S}(\theta, \theta')$, those in which $\theta$ has at least $n_{\min}$ untreated and $\theta'$ at least $n_{\min}$ treated units, with $\pi$ renormalised over them, and for each pair the audit reports the share of the two types' units that lie in them, the part of the comparison the data can balance. The protocol proposes the balanced gaps as its dominance statistics. Appendix~\ref{app:balanced} works through the example of Table~\ref{tab:example}.

If the advantaged type's return within the shared cells is non-negative, a positive balanced gap implies a disparity at equal qualification, a sufficient but not necessary sign of a failure of equality of opportunity under the declared worldview \cite{fleurbaey2008fairness, lefranc2009equality, fleurbaey2013exante}. In the survey's worked pair this return cannot be shown to be non-negative in every shared cell (Appendix~\ref{app:moreresults}). The balanced gap thus shows whether acquiring the qualification offsets the circumstance \cite{pager2003mark}, whereas the unbalanced gap, which also counts differences in agency covariates that the declaration accepts, remains descriptive.

\paragraph{Equal-qualification gap.} A more direct question compares types at the same level of the qualification. For types that differ in $P$ and agree on every other type-defining covariate, the \emph{equal-qualification gap} and its balanced version are
\begin{align}
    \Gamma &= \max_{t \in \{0,1\}}\, \max_{\theta \sim_{-P} \theta'} \big(\bar{y}_t(\theta) - \bar{y}_t(\theta')\big), \label{eq:eqq}\\
    \Gamma_{\mathrm{b}} &= \max_{t \in \{0,1\}}\, \max_{\theta \sim_{-P} \theta'} \sum_{x_A \in \mathcal{X}_A} \pi_t(x_A)\big(\bar{y}_t(\theta, x_A) - \bar{y}_t(\theta', x_A)\big), \label{eq:eqqb}
\end{align}
where each maximum runs over both orders of a pair in a context and $\pi_t(x_A)$ weights the cells by the two types' arm-$t$ units, as $\pi(x_A)$ does in \eqref{eq:balanced}, restricted in data to the cells in which both types have at least $n_{\min}$ units in arm $t$. A positive $\Gamma$ is a disparity at the same level of the qualification, though not necessarily of the agency covariates, which $\Gamma_{\mathrm{b}}$ balances, in whichever direction it runs, and it tests the formal view more directly than $D$, whereas $\Delta$ asks whether the qualification closes the gap. $\Gamma$ was added after the primary analysis and is exploratory (Appendix~\ref{app:eqq}).

Appendix~\ref{app:proofs} shows how refining a worldview changes the gaps, and Appendix Table~\ref{tab:specs} collects the three specifications of this paper.

\subsection{Decision Rule, Inference, and Reporting}
\label{sec:inference}

An aggregation rule gives an estimate, and a \emph{decision rule} turns the estimate and its uncertainty into a verdict. The rules of Section~\ref{sec:aggregation} are computed from the raw within-type arm means, without pooling information across types or fitting an outcome model. For dominance, it must allow for the maximum in \eqref{eq:dominance} selecting the pair that the data make look most extreme, whose estimate therefore overstates the gap. For every ordered pair of eligible types, a clustered max-$t$ bootstrap gives simultaneous confidence intervals for the balanced and the unbalanced gaps, which hold for all pairs at once and so for the pair the data select \cite{romano2005stepwise, mogstad2024inference, andrews2024inference}. The bootstrap draws $B$ replicates, each resampling clusters with replacement and repeating the whole pipeline (Appendix~\ref{app:inference}). For a pair $k = (\theta, \theta')$, let $\hat{g}_k$ be the estimate of $g(\theta, \theta')$, or of $g_{\mathrm{b}}(\theta, \theta')$ for the balanced gaps, $\hat{g}^{\ast}_k$ its value in a replicate, and $\hat{s}_k$ the standard deviation of $\hat{g}^{\ast}_k$ across replicates. The interval at pair $k$ is $\hat{g}_k \pm c\,\hat{s}_k$, where $c$ is the 95th percentile across replicates of $\max_{k \in \mathcal{P}} |\hat{g}^{\ast}_k - \hat{g}_k| / \hat{s}_k$, and $\mathcal{P}$ holds every ordered pair of eligible types that the gap compares, whether or not it is ordered by $\succ$, so that each gap has its own $\mathcal{P}$ and $c$. 

The bootstrap resamples the outermost level at which the data are clustered, which accounts for the levels nested in it, such as several decisions by the same decision maker or several members of the same household, and the intervals treat these clusters as sampled. With few outer clusters a claim must also hold when the inner level is resampled, and we call the requirement that both lower limits exceed $\eta$ the \emph{two-level rule}.

Each dominance gap then receives one of four verdicts. It is \emph{declared} when the lower limit at the selected pair exceeds $\eta$ at every level, a statistical finding, not a legal one, and a test only where the declaration was registered before estimation. It is \emph{ruled out} when the upper limits of all pairs entering the maximum lie below $\eta$ at every level, so that no gap of practical size remains anywhere in the comparison. It is \emph{not identified} when the design gives it no valid interval at some level, because an arm of an eligible type, or a shared cell of the selected balanced pair, lies within a single cluster there, so that resampling cannot measure its variability, or when no pair shares a cell. Otherwise it is \emph{inconclusive}, and the \emph{detectable gap}, $\eta + (c + 0.8416)\,\hat{s}_k$ at the selected pair, the true gap that this rule would declare with probability 0.8, shows how large a gap the data could have established.

The other rules are assessed differently (Appendix~\ref{app:inference} and Table~\ref{tab:tools}). The dispersion $D$ is tested against the null of equal returns, the two minima are reported with a bottom set of the types that cannot be ruled out as the worst-off one \cite{holm1979simple, gupta1965selection}, and unestimable types with partial-identification bounds on $\Delta$ \cite{manski2003partial}.

The audit also releases a \emph{challenger's frontier}, computed over a ladder of alternative declarations that differ from the primary one in the context, in the covariates on which compared units must agree, or in their tolerances. For each verdict it reports the declarations under which the verdict holds and the smallest of them that would reverse it, and it classifies each flip from declared to not declared from reported quantities alone, against the next coarser declaration on a nested ladder of tolerances and against the primary otherwise. A flip is \emph{substantive} when the new interval lies entirely below $\eta$, or when the new detectable gap is below the previous lower limit and the new estimate falls below $\eta$. It is a \emph{power loss}, reported as inconclusive rather than as a successful challenge, when the new detectable gap exceeds the previous lower limit. Other flips are unclassified.

Every setting the rule depends on is registered before estimation, and the audit releases with each verdict the type-level estimates, the interval, and the detectable gap (Appendix~\ref{app:protocol}). Its simulated counterpart, the smallest true gap that the rule detects in 80\% of data sets simulated from a declared model, reads the power of a declaration and never reaches a verdict. A declaration changed after estimation is logged and reported alongside the registered one.\label{sec:protocol}
  
\section{Demonstrations}
\label{sec:use}

The protocol runs on synthetic data against a known truth, on recruiters' stated ratings under a designed experiment, and on an observational population (Appendix Table~\ref{tab:components}). Neither real data set is a registered audit, and declarations refined during development are logged (Appendix Table~\ref{tab:registration}).

\subsection{Synthetic Markets with Known Truth}
\label{sec:synthetic}

In synthetic data with known potential outcomes and parameters of our own (Appendix~\ref{app:synthetic}), two labour markets of about 10,000 applicants, native or migrant, differ only in how recruiters treat origin. In both, natives score 16 points higher on a host-language test (30 to 100 points, a mixed covariate), recruiters reward the score, and randomised relevant experience raises the invitation rate by 0.07. In market B, recruiters also penalise migrants who score 50 to 69 by more than that return, so only market B treats migrants worse at equal score. The substantive worldview makes the score type-defining, in declared bins of $\delta + 1$ points.

On the formal grid both markets show an unbalanced origin-specific gap that is declared (0.234 and 0.334, Appendix Figure~\ref{fig:tolerance}). The audit has to tell the two apart. In market A, the gap runs entirely through the score. Balanced on the score and referral, the formal gap is $-$0.079, and at a tolerance of 19 points or less no unbalanced gap is declared either (in at most 3 of 200 simulated data sets). In market B, by contrast, balancing averages over all scores and gives 0.037, which is not declared, while a challenger who declares the score mixed at a tolerance of 19 or 9 points recovers the gap within score bins. Balanced on referral, the gap is then 0.158 and 0.148 at the two tolerances, close to the true 0.160 and 0.159, and it is declared in 183 and 165 of 200 data sets (unbalanced in 184 and 168). Balancing an agency covariate thus asks whether a gap remains on average at equal qualifications, while requiring agreement on a mixed covariate shows where it remains.

Appendix Figure~\ref{fig:tolerance} is the challenger's frontier on these data, and the criterion of Section~\ref{sec:inference} classifies its two flips (Appendix Table~\ref{tab:synthetic}). Market A's flip at $\delta = 19$ is substantive, and the truth confirms it, since the true gap falls below $\eta$. Market B's flip at $\delta = 4$ is a power loss, and the true gap is still 0.154, so only the types have become too small.

\subsection{A Factorial Survey of Recruiters and Its Limits}
\label{sec:survey}

\subsubsection{Data}
\label{sec:dataset}

We use the harmonised factorial survey of \citet{buttler2026hiring}, in which 2,506 recruiters in Germany, Norway, Poland, and Romania each rated six hypothetical applicants for one of five medium-skilled occupations, giving 15,036 vignettes. Eight applicant attributes vary: employee referral, sex, origin (native, Ukrainian, or another ethnic group defined for each country), credential country, language proficiency (B2 or C2), partnership, parenthood (a preschool-aged child or none), and the type of work experience, which is the treatment. Native applicants are never given a foreign credential or B2 proficiency. Under the substantive worldview, therefore, no migrant type with a foreign credential or B2 proficiency has a native counterpart. Fixed decks of six vignettes, assigned to recruiters at random \cite{buttler2026hiring}, balance the main effects but not the fine cells of the substantive grid, and decks form a second level of clustering (Appendix~\ref{sec:robustness}).
Recruiters state on a scale from 0 to 10 how likely they would be to invite the applicant to an interview. This stated likelihood, not an observed decision, is the outcome. It is made binary at its pooled median $c = 8$, which splits the ratings most evenly and so keeps the most information a binary outcome can hold, so that about half of the vignettes (0.505) count as invitations. This data-dependent choice is logged in Appendix Table~\ref{tab:registration}, and Appendix~\ref{sec:robustness} checks thresholds of 7 and 9.

\paragraph{Declarations.}\label{sec:empsetup} The context $K$ is the country. Occupations are pooled within types, which requires their shares to be similar across arms and types (Appendix~\ref{sec:robustness}). The worldview follows Appendix Table~\ref{tab:specs}, with all tolerances zero. Sex and origin are circumstances, and credential country, language, and parenthood are agency under the formal worldview but mixed under the substantive one. Referral and partnership are agency, and referral defines types in a variant. The audited protected attribute is origin.

$\Delta_P$, $\Gamma$, the balanced gaps, the deck bootstrap, and the analyses built on them were added after the primary analysis, and the decision rule changed from a permutation test to the simultaneous interval with the same verdicts (Appendix~\ref{app:deviations}). The protocol proposes the balanced gaps, but this demonstration was planned with the unbalanced $\Delta$, which remains its primary analysis and is descriptive by construction.

\subsubsection{Verdicts}
\label{sec:results}

\begin{table*}[t]
\centering
\footnotesize
\setlength{\tabcolsep}{3pt}
\renewcommand{\arraystretch}{1.12}
\begin{tabular}{@{}l r cc cc ccc@{}}
\toprule
 & & \multicolumn{2}{c}{Balanced} & \multicolumn{2}{c}{Unbalanced} & & & \\
\cmidrule(lr){3-4} \cmidrule(lr){5-6}
 & Types & $\Delta_{\mathrm{b}}^{\ast}$ & $\Delta_{P,\mathrm{b}}^{\ast}$ & $\Delta$ & $\Delta_P^{\ast}$ & $D$ & $\min\lambda$ & $\min\bar{y}_0$ \\
\midrule
Formal EOP & 24 & 0.128 [$-$0.17]$^{\ddagger}$ & 0.128 [$-$0.07]$^{\ddagger}$ & 0.212 [0.12] & 0.170 [0.045] & 0.0034 (.014); 0.0018$^{\ast}$ (.18) & 0.005 \{18\} & 0.280 \{7\} \\
\quad verdict & & n.i. & n.i. & declared & inconclusive & & & \\
Substantive$^{\dagger}$ & 144 & n.i. & n.i. & n.i. & n.i. & n.i. & n.i. & n.i. \\
\bottomrule
\end{tabular}
\caption{Verdicts under the formal and the substantive worldview (raw estimates). Dominance gaps are shown with the lower limit of the deck-clustered simultaneous 95\% interval in brackets. Dominance is declared when both this limit and the recruiter-clustered limit given in the text exceed $\eta = 0.05$. $D$ is reported overall and within country, each with the $p$-value of the deck-clustered test of equal returns. The two minima are shown with the size of their Holm bottom set in braces, and the second row gives each dominance verdict under the two-level rule, where a failure to declare is not evidence that no gap exists. $D$, $\min\lambda$, $\min\bar{y}_0$, and $\Delta$ were planned before the primary analysis. $^{\ast}$ marks a quantity added after it, exploratory. $^{\ddagger}$ marks a balanced gap not identified at the deck level, because each shared cell rests on one deck, with its recruiter-clustered lower limit shown instead. $^{\dagger}$ marks the substantive row as not identified (n.i.), because substantive types lie within single decks, with its estimates in Appendix~\ref{app:moreresults}. \emph{Types}: eligible types.}
\label{tab:results}
\end{table*}

The planned pooled contrast, untreated natives against treated migrants without forming types (Appendix~\ref{app:balanced}), is 0.075 and is not declared under the two-level rule, narrowly, since its deck lower limit lies just below $\eta$ (recruiter interval 0.053 to 0.097, deck 0.047 to 0.102).

\paragraph{Dispersion of returns.} The formal primary rule $D$ is beyond chance against the null of equal returns ($p = .014$ under deck resampling), but 45\% of it lies between countries, and within countries it is not ($p = .18$, Appendix~\ref{app:moreresults}).

\paragraph{Dominance on the formal grid.} The planned unbalanced formal $\Delta$, 0.212 in Germany between untreated native women and treated men of another ethnic group, is declared (deck interval 0.121 to 0.302, recruiter 0.091 to 0.332). It concerns the gap and not the ordering of the pair, since the treated type's return, 0.024 (deck interval $-$0.030 to 0.075), may be negative. As the largest of many gaps it overstates the gap at its pair, which is 0.176 on average when the pair is selected on half of the recruiters and estimated on the other half, and the additive model without interactions implies 0.121 (Appendix~\ref{app:moreresults}). The origin-specific gap, 0.170, is not declared at $\eta = 0.05$ (deck 0.045, recruiter 0.054) but would be at $\eta = 0.03$ or at a rating threshold of 7, whereas at a threshold of 9 neither gap is declared. Balanced on the formal worldview's agency covariates, both gaps are 0.128, but every shared cell's treated units come from a single deck, so the balanced gaps are not identified at the deck level. Under recruiter resampling they are inconclusive (lower limits $-$0.17 and $-$0.07, Appendix~\ref{app:balanced}). The substantive grid is likewise not identified. Appendix~\ref{app:moreresults} works through one pair and a challenger who declares parenthood mixed, which changes no dominance verdict.

\paragraph{The challenger's frontier.} The ladder has 9 declarations, which keep sex as a circumstance and vary which of credential, language, and parenthood also enter $F$ (Figure~\ref{fig:frontier}, Appendix~\ref{app:moreresults}). Its verdicts use recruiter resampling alone, because the deck bootstrap is degenerate on the finer grids, so this frontier is a sensitivity analysis. The unbalanced $\Delta$ clears $\eta$ at 6 declarations, and the origin-specific $\Delta_P$, which the registered rule does not declare, at the formal primary alone. Compared with the formal primary by the criterion of Section~\ref{sec:inference}, every flip is a power loss, because the detectable gaps of the flipped declarations, 0.39 to 0.55 for $\Delta$ and 0.23 to 0.53 for $\Delta_P$, exceed the formal lower limits of 0.091 and 0.054. Taken together, the survey shows a descriptive dominance gap that the design identifies and a balanced comparison that it does not identify across decks.

\subsection{Census Microdata}
\label{sec:census}

In census microdata from the 2022 American Community Survey for California and Texas (Appendix~\ref{app:acs}), the treatment is a bachelor's degree and the outcome is employment. The context is state, age band, and sex, and members of a household are resampled together. Balanced on the formal worldview's agency covariates, marital status and English ability in the two levels of the Census Bureau's definition of limited proficiency, the formal gap is 0.055 with a household-clustered simultaneous interval of $-$0.041 to 0.151, so its verdict is inconclusive, assuming that marital status and English ability are determined before the degree. The equal-qualification gap is declared unbalanced, 0.170 (0.102 to 0.238), and inconclusive balanced, 0.127 ($-$0.053 to 0.307). With English in five levels it is also inconclusive. A challenger who drops age from the context rules out a gap of practical size, but narrowly (largest upper limit 0.0499) and under unweighted household resampling, and the comparison then spans age groups. With agreement required on years since entry, the unbalanced gap rises from 0.18 to about 0.63 as the tolerance tightens. Its pairs, however, also differ in time since arrival, so it is not dominance by origin as such.
  
\section{What the Declaration Determines}
\label{sec:discussion}

The demonstrations bring out three themes. First, the declaration determines what a gap means. Unbalanced gaps mix circumstances with agency covariates that a worldview accepts, and balancing separates the two where the data allow. In the survey, the unbalanced gap of 0.212 is declared but descriptive, because the compared types also differ in agency covariates. At a common mix of agency covariates, both the dominance gap and the more direct equal-qualification gap are not identified across decks, so the balanced statistics the protocol proposes establish no gap on either real data set. This is a limit of the data rather than of the statistic, which the synthetic markets declare where the score defines types and a gap exists (Section~\ref{sec:synthetic}).

Second, the declaration determines what the data can support. The gap the rule can detect rises from 0.21 on the formal grid, under the two-level rule, to 0.45 on the substantive grid, under recruiter resampling alone, so an inconclusive verdict on the finer grid says little about whether a gap exists. For data collection this means that a factorial survey meant for such an audit should spread each profile over several decks, and an observational audit should record when each covariate was fixed (Appendices~\ref{app:moreresults} and~\ref{app:limitations}).

Third, the worldview has a legal reading (Appendix Table~\ref{tab:legal}). An origin gap among applicants who agree on every recorded attribute (the survey's 0.173, Appendix~\ref{app:moreresults}) approximates, for an ethnic rather than a nationality contrast, the comparison that bears on direct discrimination \cite{cjeu2015chez, eudirective200043}. Only a genuine and determining occupational requirement, where a member state provides for one, and not a declared worldview, can take such treatment outside the prohibition (Art.~4 of Directive 2000/43/EC). The difference between the unbalanced and the balanced gap, which is not a decomposition, may bear on indirect discrimination. Indirect discrimination also needs an identified provision, criterion, or practice, typically shown by the share of each group it affects, neither of which the audit supplies, and it admits objective justification. In either case the audit record gives a respondent a specific declaration to defend, which alone does not discharge the burden, and a claimant one to contest.

\section{Limitations and Future Work}
\label{sec:futurework}

The tolerance simplifies partial responsibility. No audit can condition on circumstances it does not record, every declared covariate must be fixed before the qualification, and conditioning on a mixed covariate can induce associations where it is a common effect of other variables (Appendix~\ref{app:limitations}). The max-$t$ intervals may be inaccurate with many small types, the ordering of the selected pair is not itself tested, the two-level rule is only as valid as its bootstrap with 24 decks (Appendix~\ref{app:inference}), the balanced gap's weights and ordering are declared choices, and verdicts read across a ladder are not adjusted for multiplicity. In the demonstrations, the synthetic data are of our own design, the survey's 24 decks leave a type's within-deck variability unestimated, and the census assumes that marital status and English ability precede the degree and ignores survey weights and unrecorded confounding. Future work should run externally registered audits of deployed systems.\label{sec:concluding}

\section*{Ethical Considerations and Adverse Impacts Statement}

The demonstrations use synthetic data, public-use census microdata, and a published factorial survey in which recruiters rated hypothetical applicants \cite{census2023acs, buttler2026hiring}. No real applicants appear in the survey, we collected no new data, and all data are used as released. The survey team obtained informed consent from the recruiters and the ethics approvals reported in \citet{buttler2026hiring}, and the released survey contains no personal data.

The framework could be misused in two directions. A permissive worldview could be chosen to legitimise a disparity, and a gap could be read as discrimination under a worldview that does not condemn it. Registration before estimation, reporting which agency covariates differ between the compared types, the challenger's frontier, and the released code reduce these risks but do not remove them. The audit record also gives those who act for affected applicants, such as equality bodies, trade unions, or litigants' experts, a specific declaration to contest. An equality body that reads parenthood as partly circumstance, for instance, can declare it mixed and rerun the audit, and in the survey the unbalanced gap then rises from 0.212 to 0.258 and is still declared (Appendix~\ref{app:moreresults}). Non-verdicts fall most often on the smallest types, which are often the most disadvantaged, and the census gaps concern a population, not any employer. Survey gaps for named countries come from stated ratings and are not rankings of national labour markets, and a dominance finding is statistical evidence, not a legal finding of discrimination, while a failure to find dominance is not evidence of its absence. Applying the protocol to real applicants requires processing data on ethnic origin, a special category of personal data under Art.~9 of the General Data Protection Regulation \cite{euregulation2016679}. Providers of high-risk AI systems could already process such data where strictly necessary to detect and correct bias, and since the Digital Omnibus \cite{euregulation20261744} so may deployers, such as an employer using a recruitment system, and providers and deployers of other AI systems, where the bias threatens health and safety, fundamental rights, or prohibited discrimination, under the same cumulative safeguards (Art.~4a of the AI Act \cite{euregulation20241689}). An audit of human decisions, such as those the survey models, still needs a ground under Art.~9(2) of the GDPR together with a lawful basis under Art.~6. Some member states restrict the collection of ethnic-origin data, and inferring ethnicity from names or birthplace is itself such processing \cite{cjeu2022ot}. The GDPR applies in Norway through the EEA Agreement, whereas the AI Act applies there only once incorporated into it. A challenger also needs the data, which usually only the respondent or a regulator holds, so an audit record is most useful where an equality body or a court can require its release \cite{cjeu2012meister}.

\section*{Generative AI Usage Statement}

Generative AI tools by Anthropic (Claude Opus 4.7, Claude Sonnet 5.5, Claude Opus 5.5, and Claude Fable 5.1), accessed through Claude Code and claude.ai, were used under the authors' direction. They assisted with the development and testing of analysis code, notebooks, and figure scripts, with searching for studies for the literature review, with manuscript drafting and revision, including technical arguments and proofs, with reference and numerical verification, and with structured manuscript reviews. The authors actively contributed to these processes, checked every proof step by step, independently assessed the scientific arguments, and verified reported results against saved outputs, and every reported number is traced to a saved notebook output by an automated check released with the code. The authors retain full responsibility for the manuscript's accuracy, originality, and conclusions.

\bibliographystyle{ACM-Reference-Format}
\bibliography{references}

\appendix

\FloatBarrier
\section{Related Approaches and Other Decision Settings}
\label{app:related}

Table~\ref{tab:related} compares the protocol with related approaches, Table~\ref{tab:components} shows which components each demonstration exercises, and Table~\ref{tab:settings} sketches the protocol in other decision settings.

\begin{table*}[t]
\centering
\footnotesize
\setlength{\tabcolsep}{2.5pt}
\renewcommand{\arraystretch}{1.12}
\begin{tabular}{@{}l cccccccc@{}}
\toprule
Approach & Worldview & Mixed & Balancing & Unit-level & EOP rule & Uncovered & Sensitivity & Decomp. \\
\midrule
\multicolumn{9}{@{}l}{\emph{Equality of opportunity}} \\
EOP measurement, fixed circumstances \cite{ferreira2011measurement} & $\bullet$ & -- & -- & -- & $\bullet$ & -- & -- & -- \\
EOP measurement, data-selected partition \cite{brunori2023roots} & $\circ$ & -- & -- & -- & $\bullet$ & -- & -- & -- \\
Dominance between types \cite{lefranc2009equality} & $\circ$ & -- & -- & -- & $\bullet$ & -- & -- & -- \\
\midrule
\multicolumn{9}{@{}l}{\emph{Algorithmic and causal fairness}} \\
Moral framework for fair ML \cite{heidari2019moral} & $\bullet$ & -- & -- & -- & $\bullet$ & -- & -- & -- \\
Fair equality of chances \cite{loi2024fair} & $\bullet$ & -- & -- & $\circ$ & -- & -- & -- & -- \\
Counterfactual and path-based causal fairness \cite{chiappa2019path, kilbertus2017avoiding, kusner2017counterfactual, plecko2024causal} & $\bullet$ & $\circ$ & -- & -- & -- & -- & -- & $\circ$ \\
Stage-specific discrimination estimand \cite{gaebler2022causal} & -- & -- & -- & $\circ$ & -- & $\circ$ & $\circ$ & -- \\
Gap-closing estimand \cite{lundberg2024gap} & $\circ$ & -- & $\circ$ & -- & -- & -- & -- & $\circ$ \\
Individual fairness \cite{dwork2012fairness} & -- & -- & -- & $\bullet$ & -- & -- & -- & -- \\
\midrule
\multicolumn{9}{@{}l}{\emph{Matching, situation testing, and audits}} \\
Situation testing \cite{alvarez2023counterfactual, luong2011knn, zhang2016situation} & $\circ$ & -- & -- & $\bullet$ & -- & -- & -- & -- \\
Coarsened exact matching \cite{iacus2012causal} & -- & $\circ$ & $\circ$ & $\bullet$ & -- & $\bullet$ & -- & -- \\
Matching decomposition \cite{nopo2008matching} & -- & -- & $\bullet$ & $\bullet$ & -- & $\bullet$ & -- & $\bullet$ \\
Allowable-covariate adjustment \cite{jackson2021meaningful, mcguire2006implementing} & $\bullet$ & -- & $\bullet$ & -- & -- & -- & -- & $\bullet$ \\
Multiverse and sensitivity analysis \cite{cinelli2020making, simson2024one, steegen2016multiverse} & -- & -- & -- & -- & -- & -- & $\circ$ & -- \\
Explainable discrimination \cite{kamiran2013quantifying} & $\bullet$ & -- & $\circ$ & -- & -- & -- & -- & $\bullet$ \\
Exempt-feature decomposition \cite{dutta2020information} & $\bullet$ & -- & -- & -- & -- & -- & -- & $\bullet$ \\
\midrule
This paper & $\bullet$ & $\bullet$ & $\bullet$ & $\bullet$ & $\bullet$ & $\bullet$ & $\bullet$ & -- \\
\bottomrule
\end{tabular}
\caption{Components of the proposed protocol implemented by related approaches ($\bullet$ implemented, $\circ$ partially implemented, -- not implemented). \emph{Worldview} is a declared assignment of attributes to legitimate and illegitimate sources of difference (Section~\ref{sec:normative}), partial where the circumstances are given or selected by the data. \emph{Mixed} means attributes on which compared units must agree within a declared tolerance (Section~\ref{sec:types}), partial for declared bins without a normative assignment and for path-specific formulations. \emph{Balancing} means compared groups reweighted or matched to a common distribution of attributes that may legitimately differ. \emph{Unit-level} means outcomes compared between matched or stratified units rather than group averages. \emph{EOP rule} is aggregation drawn from the theory of equality of opportunity. \emph{Uncovered} is explicit reporting of units without a valid comparison. \emph{Sensitivity} shows how a conclusion changes under alternative normative declarations, partial where the alternatives concern confounding or analytic choices. \emph{Decomp.} splits a disparity into parts along pathways or components, partial where only some cited formulations do so. Assessments refer to the cited formulations, and the columns are the components of this protocol, so the table shows coverage rather than overall merit.}
\label{tab:related}
\end{table*}

\begin{table}[!htb]
\centering
\footnotesize
\setlength{\tabcolsep}{4pt}
\begin{tabular}{@{}l ccc@{}}
\toprule
Component of the protocol & Synthetic & Survey & Census \\
\midrule
Declared worldview and specifications & $\bullet$ & $\bullet$ & $\bullet$ \\
Tolerance through declared bins & $\bullet$ & & $\bullet$ \\
Matched covariate with one-to-one matching & $\bullet$ & check & $\bullet$ \\
Balanced dominance gap & $\bullet$ & $\circ$ & $\bullet$ \\
Agency diagnostic of selection into the qualification & $\bullet$ & $\bullet$ & $\bullet$ \\
Unestimable types and partial-identification bounds & $\bullet$ & $\bullet$ & \\
  Clustered simultaneous intervals & applicants & recruiters, decks & households \\
Detectable gap & $\bullet$ & $\bullet$ & $\bullet$ \\
Verdicts shown & D, I & D, I, N & D, I, N, R \\
A challenger's re-declaration & $\bullet$ & $\bullet$ & $\bullet$ \\
Comparison with the truth & $\bullet$ & & \\
\bottomrule
\end{tabular}
\caption{Which components of the protocol each demonstration exercises. The synthetic data with known potential outcomes show the components against the truth, the factorial survey shows them on recruiters' stated ratings with the limits a designed experiment imposes, and the census application shows them in an observational population. $\bullet$: fully demonstrated. $\circ$: across recruiters only, not identified across decks. \emph{Check}: the caliper case runs on the survey but adds nothing, because its mixed covariates have two levels (Appendix~\ref{app:caliper}). Verdicts (Section~\ref{sec:inference}): D declared, I inconclusive, N not identified, R ruled out.}
\label{tab:components}
\end{table}

\begin{table*}[!htb]
\centering
\footnotesize
\setlength{\tabcolsep}{3pt}
\renewcommand{\arraystretch}{1.15}
\begin{tabular}{@{}p{0.12\textwidth} p{0.11\textwidth} p{0.15\textwidth} p{0.1\textwidth} p{0.11\textwidth} p{0.17\textwidth} p{0.14\textwidth}@{}}
\toprule
Setting & Unit & Treatment (qualification) & Outcome & Protected attribute & Mixed covariate, with tolerance & Agency covariate \\
\midrule
Hiring (this paper) & rated applicant & relevant experience & invitation & origin & language level (exact) & referral, partnership \\
Lending & loan application & stable employment record & approval & ethnicity & length of credit history (in years, tolerance in years) & field of education \\
University admissions & applicant & advanced coursework & admission & parental education & entrance-test score (tolerance in points) & school track chosen before the coursework \\
Algorithmic screening & CV scored by a model & a certification, toggled in counterfactual inputs & shortlisting & sex & career gap (in months) & listed skills \\
\bottomrule
\end{tabular}
\caption{Illustrative instantiations of the protocol in other decision settings; only the first row is analysed in this paper. Every agency covariate must be fixed before the qualification. The assignment of each covariate is itself a declaration that an auditor in that setting would make and register. In algorithmic screening, counterfactual inputs make the treatment randomised by construction, so that the selection term is zero.}
\label{tab:settings}
\end{table*}

\FloatBarrier
\section{Protocol Details}
\label{app:method}

This appendix collects the methodological details that Section~\ref{sec:methodology} summarises.

\subsection{Types and Tolerances}
\label{app:types}

Table~\ref{tab:roles} lists the role each class of covariate can take.

A worldview determines the membership of $F$ but not the strictness with which each member constrains comparison. Each $j \in F$ is declared type-defining, matched, or both. A type-defining covariate defines strata across which no comparison is made. A matched covariate permits comparison subject to a bound on the within-pair difference. In both cases strictness is governed by a tolerance $\delta_j \ge 0$ on the absolute difference $|x_j - x'_j|$, with the levels of an ordinal covariate coded as consecutive integers. On a nominal covariate the difference is read as $0$ between equal levels and $1$ between different ones, so a tolerance has only two meaningful values, $\delta_j = 0$, which requires agreement, and $\delta_j \ge 1$, which imposes no constraint, so that a matched nominal covariate is held at zero tolerance, and treating some of its levels as comparable and others not is a declared coarsening of a type-defining covariate. The type-defining covariates are coarsened jointly by the declared type partition of Definition~\ref{def:type}, whose blocks have members within $\delta_j$ of one another on each mixed type-defining covariate, so that the tolerance sets the resolution of the strata, and the blocks are declared rather than derived, because closeness is not transitive (B1 lies within one step of B2 and B2 within one step of C1, but B1 and C1 are two steps apart). A matched covariate does not define strata and instead contributes the caliper $|X_{ij} - X_{kj}| \le \delta_j$ to every compared pair (Section~\ref{sec:estimation}). Zero tolerance requires exact agreement. A declared tolerance differs from the approach of \citet{roemer1998equality}, who ranks units on a graded covariate within their type and reads the whole rank as effort. A tolerance instead lets only differences up to a declared size count as the applicant's own, and it applies equally to categorical covariates such as credential country, for which no rank exists.

\begin{table}[!htb]
\centering
\footnotesize
\setlength{\tabcolsep}{3pt}
\renewcommand{\arraystretch}{1.15}
\begin{tabular}{@{}p{0.2\textwidth} p{0.43\textwidth} p{0.3\textwidth}@{}}
\toprule
Declared class and role & How it enters the comparison & Example in this paper \\
\midrule
Context $K$ & defines strata under every worldview; declared and open to challenge & country; labour market \\
Circumstance $C$ & defines types; compared units agree exactly & sex, origin \\
Mixed $M$, type-defining & defines types in declared blocks whose members lie within $\delta_j$ (Section~\ref{sec:types}) & test score in bins of $\delta + 1$ points \\
Mixed $M$, matched & within a type, treated and control units are matched one to one within $\delta_j$; may differ across types (Section~\ref{sec:estimation}) & test score within 2 points \\
Agency $A$ & compared units need not agree; balanced across the compared types in the dominance check \eqref{eq:balanced}; its imbalance between the arms is reported & referral, partnership \\
\bottomrule
\end{tabular}
\caption{The declared classes of covariates and how each enters the audit. The assignment is the auditor's normative declaration, and the role and tolerance of a mixed covariate are its technical declaration.}
\label{tab:roles}
\end{table}

\subsection{The Caliper Case}
\label{app:caliper}

When $F_{\mathrm{match}} \neq \emptyset$, not every treated--control pair within a type is admissible under \eqref{eq:caliper}. The audit then selects a maximum-cardinality one-to-one matching among the admissible pairs,
\begin{equation}
\max_{m \in \{0,1\}^{E_\theta}}\ \sum_{(i,k)\in E_\theta} m_{ik}
\quad \text{subject to}\quad \sum_{k} m_{ik} \le 1\ \ \forall i,\qquad \sum_{i} m_{ik} \le 1\ \ \forall k,
\label{eq:mip}
\end{equation}
chooses among maximum matchings the one with the smallest total scaled difference, and breaks remaining ties with the registered seed. Because the caliper is checked pair by pair, \eqref{eq:mip} is a bipartite matching problem solved in polynomial time, in contrast to the group-level constraints of cardinality matching \cite{zubizarreta2012using}. The matching never uses the outcome, so that the permutation null keeps it fixed, whereas the bootstrap recomputes it on every replicate. The arms of a type are then of equal size, $\lambda(\theta)$ is the mean within-pair difference, every rule except the maximin floor, which judges the prospects of the whole type, refers to the matched population, and the audit reports retention, balance on $F_{\mathrm{match}}$, the agency diagnostic on the matched units, and the profiles of the discarded units.

As a check that the tolerance machinery runs on the survey, the substantive grid was re-run with language declared matched (types defined by country, sex, origin, credential, and parenthood, 80 types) at tolerances of zero and one step. Both tolerances select the same 5,729 pairs, because language has two levels and within every type the same arm is the smaller one at both levels, so that a B2 to C2 pair is never needed to enlarge the matching. The matched population keeps 11,458 of 15,036 vignettes, and 95\% of the discarded vignettes are migrants, since native applicants never hold B2 proficiency, so that the matched population covers migrants less fully than natives, which is the change of estimand that Section~\ref{sec:estimation} warns of. On the matched population $\Delta = 0.350$ and $\Delta_P = 0.244$, and because language is matched, the compared types need not agree on it, and the gaps resemble those of a grid on which language does not define types. The check shows that a tolerance adds nothing in a design with two language levels, and its use is for finely graded covariates such as the test score of Section~\ref{sec:synthetic}.

\subsection{The Least-Rewarded Type and the Maximin Floor}
\label{app:minima}

The least-rewarded type \eqref{eq:roemer}, after Roemer, is the type whose qualification is least rewarded.

Roemer asks whether the same effort earns the same reward across circumstances, and because the treatment here is a qualification rather than effort (Section~\ref{sec:notation}), the rule asks which type the same qualification rewards least, inspired by Roemer's criterion without instantiating it. Arm rates are reported alongside, since a low return can also reflect a ceiling, a type whose untreated members already reach the outcome so often that the qualification has little room to raise it.

The maximin floor \eqref{eq:maximin}

is the min-of-means criterion of \citet{vandegaer1993}, Rawlsian in spirit \cite{rawls1971theory}, which judges the prospects a type faces \cite{ramos_vandegaer_2016} and so counts unequal access to the qualification as part of its disadvantage. Where a design assigns the qualification, $\bar{y}(\theta)$ reflects the assignment shares rather than the type's opportunities, and the floor at the untreated level, $\theta_{\mathrm{W}}^0 = \operatorname*{arg\,min}_{\theta} \bar{y}_0(\theta)$, is the variant to declare.

\subsection{The Balanced Gap}
\label{app:balanced}

Treat the six profiles of Table~\ref{tab:example} as a population and use both potential outcomes. Under the formal worldview, the five Ukrainian women in Germany form one type (the context is the country, and the $n_{\min}$ filter is set aside for this illustration) with $\bar{y}_0 = \bar{y}_1 = 0.2$, and Lukas forms another with $\bar{y}_0 = \bar{y}_1 = 1$. Lukas's type is ordered above the women's, and $\Delta = 1 - 0.2 = 0.8$, so a German man without relevant experience fares better than a Ukrainian woman with it. The two types differ in sex as well as in origin, so that no pair qualifies for $\Delta_P$.

In Table~\ref{tab:example}, under the formal worldview, Lukas shares his combination of agency covariates only with Kateryna. The balanced gap therefore compares Lukas without relevant experience ($Y_i(0) = 1$) with Kateryna with it ($Y_i(1) = 0$). It is a gap of 1 on one shared cell that holds two of the six applicants, and the other four women enter no balanced comparison. Each side of that cell is a single applicant, below any minimum cell size, so in data the audit would report the balanced gap as not identified rather than declared (Section~\ref{sec:inference}).

A shared cell needs at least $n_{\min}$ units on each side because a smaller cell whose outcomes are all equal has no bootstrap variance. Every shared cell of the survey holds at least 11 units on each side, so the minimum cell size changes no survey result. The cells of the agency covariates, their shares $\pi$, and the shared cells $\mathcal{S}(\theta, \theta')$ of Section~\ref{sec:aggregation} are fixed on the full sample, so that the estimand is fixed, and each bootstrap replicate recomputes the cell means and renormalises $\pi$ over the shared cells present in it, and a pair whose shared cell is missing from replicates at a level is not identified at that level. Pairs are ordered by the whole-type baselines, as for $\Delta$, because which type is advantaged is a property of the types, so that the advantaged type need not be advantaged within the shared cells, and requiring the disadvantaged type to have both arms in every shared cell would leave 60\% of the formal pairs of the survey without a shared cell, since the fractional design ties most combinations of attributes to one level of experience. In the survey the formal worldview balances the 32 cells of credential, language, parenthood, referral, and partnership, and the median pair of formal types shares cells that hold 24\% of its vignettes, and the substantive worldview balances the four cells of referral and partnership. In simulation from the additive model with recruiter shifts, rerun under the minimum cell size, which changes no simulated result (Appendix~\ref{app:moreresults}, 100 data sets per scale, 400 replicates), the balanced rule on the formal grid never declares dominance without an origin effect, its interval covers the true balanced gap at the selected pair in 99.3\% ($\Delta_{\mathrm{b}}$) and 98.6\% ($\Delta_{P,\mathrm{b}}$) of data sets, and the gaps it detects in 80\% of surveys, under recruiter resampling, which ignores profile effects, are 0.34 for $\Delta_{\mathrm{b}}$ and 0.30 for $\Delta_{P,\mathrm{b}}$, against 0.19 and 0.17 for the unbalanced gaps, so that balancing on few shared cells costs power. Its average counterpart, the \emph{pooled contrast}, compares untreated advantaged with treated disadvantaged units without forming types and has a valid bootstrap interval, and the audit reports both, since $\Delta$ can detect dominance concentrated in one type that the average conceals. If the disadvantaged type's return is non-negative, an unbalanced gap above $\eta$ also implies that the two baselines differ by more than $\eta$, so that the gap and the ordering agree. Where the agency covariates are randomised independently of the circumstances and the treatment and every cell is shared, the balanced and unbalanced gaps of a pair agree in expectation. In the survey the pooled contrast for Ukrainian migrants alone is 0.070 (recruiter interval 0.047 to 0.095).

\subsection{The Equal-Qualification Gap}
\label{app:eqq}

The pairs of $\Gamma$ are the ordered pairs of eligible types in a context that differ in $P$ and agree on every other type-defining covariate, each entering once per arm, and its simultaneous interval runs over all of them in both arms. No ordering by baseline is needed, since the larger gap of a pair in either direction is the disadvantage. $\Gamma_{\mathrm{b}}$ weights each shared cell by the two types' units in it in arm $t$ and requires $n_{\min}$ units per type in it, because a smaller cell whose outcomes are all equal has no bootstrap variance. As for the balanced dominance gaps, the cells, weights, and shared cells are fixed on the full sample, and a gap is not identified at a level when a shared cell of its pair is missing from replicates at that level or rests on a single cluster. The same minimum applies to the balanced dominance gaps (Section~\ref{sec:aggregation}). In the survey the formal grid has 48 such pairs. The selected pair of $\Gamma$, untreated native women and untreated women of another ethnic group in Germany, is invited at rates of 0.668 and 0.396. Within one arm, $\Gamma$ is 0.272 among untreated and 0.271 among treated applicants, between natives and applicants of another ethnic group in Germany (women and men, deck lower limits 0.172 and 0.169), and both are declared, with a detectable gap of 0.19 under recruiter resampling, and over both arms the deck interval of $\Gamma$ is 0.164 to 0.381 and the recruiter interval 0.157 to 0.387. Balanced, it is 0.309 among untreated women in Germany and 0.351 among treated women in Poland (recruiter interval 0.105 to 0.596), a contrast that may turn on nationality rather than ethnic origin, and a shared cell of the selected pair is missing in 91\% and 79\% of deck replicates, so neither is identified across decks, and the detectable gap under recruiter resampling rises to 0.36. In the census, the unbalanced $\Gamma$ compares US-born and Mexican-born women aged 35 to 44 in Texas without a degree, and over 240 pairs the household-clustered detectable gap is 0.13 for $\Gamma$ and 0.27 for $\Gamma_{\mathrm{b}}$. In the synthetic markets, on the released data set and without the Monte Carlo of the balanced dominance gap, the interval of $\Gamma_{\mathrm{b}}$ covers the true gap at the selected pair under all 14 declarations and markets. It is declared in market B under every declaration and in market A only at tolerances of 39 and 19 points, where the true gap at the selected pair, 0.222 and 0.093, exceeds $\eta$, so it declares no gap that the truth lacks.

\subsection{Inference}
\label{app:inference}

\begin{table}[!htb]
\centering
\small
\begin{tabular}{@{}p{0.34\textwidth} p{0.6\textwidth}@{}}
\toprule
Tool & Question it answers \\
\midrule
Simultaneous (max-$t$) intervals (decision rule) & Does the gap at the selected pair exceed the margin $\eta$, allowing for the selection of the pair and for clustering at every level? \\
Test of equal returns (for $D$) & Is the dispersion of returns larger than chance would produce if every type, or every type within its context, had the same return? \\
Permutation screen & Does origin affect outcomes at all among units that agree on everything else? \\
Minimum detectable $\Delta$ & How large a true gap could this grid detect under the decision rule, so that a non-rejection can be read? \\
Holm bottom set & Which types cannot be ruled out as the worst-off type? \\
Partial-identification bounds & How large could $\Delta$ be if the unestimable types were as extreme as possible? \\
\bottomrule
\end{tabular}
\caption{The inference tools of the audit and the question each answers.}
\label{tab:tools}
\end{table}

The primary estimates are the raw within-type estimates, to which every unit of the matched population contributes. A clustered bootstrap, which resamples clusters with replacement at a registered level and repeats the entire pipeline in each replicate, including the matching in the caliper case, describes the sampling variability of type-level quantities. In the survey each recruiter rates six vignettes, so recruiters are the clusters. Under exact matching on discrete covariates this is a stratified cluster bootstrap and avoids the failure documented for nearest-neighbour matching \cite{abadie2008failure}, whereas with nonzero calipers on continuous covariates its validity is less well established, and the pair-based inference of \citet{abadie2022robust} offers an alternative where dependence across units can be ruled out. Percentile intervals for the minimum, the maximum, and the dispersion are not used for decisions, because these are not smooth functionals of the data and such intervals are biased towards more extreme values. The decision rule for dominance instead studentises the gap at every ordered pair of types and takes the 95th percentile of the maximum over all pairs, which gives intervals valid simultaneously for every pair, and hence for the pair the data select and for the data-dependent ordering by baseline. Pairs whose bootstrap gap never varies carry no information and are left out of the maximum, and the intervals are not truncated at the logical bounds of the gap. The margin $\eta$ serves both as the ordering margin and as the decision threshold, because it is declared as the smallest gap of practical interest, so that a pair is ordered, and a gap counts as a violation, only when it is at least that large. Because the two-level rule declares only when both lower limits exceed $\eta$, its chance of a false declaration is at most the smaller of the two levels' sizes, and so at most that of whichever level is valid, the deck level under deck-level dependence and the recruiter level when decks are independent, although the validity of either still rests on the bootstrap, with only 24 decks at the outer level.

The two minima and the dispersion need more care, because neither is a smooth functional of the data. For the $\arg\min$ in \eqref{eq:roemer} and \eqref{eq:maximin} the audit reports a bottom set, the types $\theta$ for which a one-sided test of $\lambda(\theta) > \lambda(\theta_{\mathrm{R}})$, or of $\bar{y}(\theta) > \bar{y}(\theta_{\mathrm{W}})$ (with $\bar{y}_0$ for the untreated-level floor), fails to reject at level $\alpha$ after Holm correction \cite{holm1979simple} over $|\Theta| - 1$ comparisons, each with a $z$-statistic whose arm variances are pooled across types and without clustering. This is a subset-selection procedure in the sense of \citet{gupta1965selection} rather than a confidence set for the minimiser, and the rank confidence sets of \citet{mogstad2024inference} would give joint coverage at a further loss of precision. A large set is itself a result, namely that the data do not identify the worst-off type, and because the tests ignore clustering the sets are if anything too small, so that this conclusion is conservative. The dispersion $D$ is non-negative and inflated by noise, so its test imposes the null of equal returns, shifting treated outcomes so that every type has the same return (the shifted outcomes leave $\{0, 1\}$, which $D$, a function of means, allows) and recomputing $D$ on the same bootstrap replicates, and the one-sided $p$-value is $(1 + L)/(1 + B)$, where $L$ of the $B$ replicates give a dispersion at least as large as the observed one \cite{phipson2010permutation}.

The permutation screen asks a different question, whether the audited attribute affects outcomes at all. Its null shuffles outcomes among units that agree on the context, the treatment arm, and every covariate other than the audited attribute, so that only the link between that attribute and the outcome is broken, and the one-sided $p$-value is $(1 + L)/(1 + B)$, where $L$ of $B$ permutations are at least as extreme as the observed statistic \cite{phipson2010permutation}. The fractional design restricts this null, since only 88 of the 400 cells defined by country, arm, and the six other attributes contain more than one origin, and they hold 36\% of the vignettes. Where a covariate is nested in the audited attribute, as years since entry and citizenship are in origin in Appendix~\ref{app:acs}, or nearly so, as English ability is, the null shuffles outcomes within cells that do not use it, and so reads that the attribute and the characteristics nested in it have no effect. Because the screen ignores clustering its null is too tight, and it decides no verdict.

The imbalance of an agency covariate reported in Section~\ref{sec:estimation} is the size-weighted mean over types of the absolute difference between the arms in the share of the covariate's level, over types with more than five units in each arm, and the interaction bound multiplies each type's imbalance by the largest effect of that covariate on the untreated rate seen within any formal type. On the formal grid the imbalances are 0.02 and 0.04, and on the substantive grid the bias averages 0.006 and reaches 0.014 under additive effects, but under interactions it could average 0.13 and reach 0.21. Finally, unestimable types are absent from every aggregate, which biases all rules towards larger and typically more advantaged types. Types with both arms but fewer than $n_{\min}$ units in one are left out of the rules and the bounds and counted as uncovered. For unestimable types with at least $n_{\min}$ units in total, the audit imputes arm rates of $0$ and $1$ in whichever direction most raises $\Delta$ and reports the resulting partial-identification bounds \cite{manski2003partial}, stating for every rule how many unestimable types there are and which they are. The bounds are informative only when few such types exist.

\subsection{Registration and Reporting}
\label{app:protocol}

A registration contains every declaration in the first box of Figure~\ref{fig:overview}, as Table~\ref{tab:registration} shows for the survey. The released output contains, for each type, the arm rates, the return, the retention and balance diagnostics, the imbalance of agency covariates, and the estimability status, and, for each rule, the estimate, the simultaneous interval and verdict for a dominance gap, the $p$-value, the bottom set, the partial-identification bounds, and the detectable gap. A challenger who rejects a declaration repeats the audit with the released code under their own and reports the difference, so that disagreement about fairness is located in a specific line of the registration rather than in the verdict as a whole.

\subsection{Limitations of the Framework}
\label{app:limitations}

The framework classifies covariates but takes as given the qualification whose return it audits. In the survey, relevant work experience is at least as circumstance-laden as language proficiency, and a substantive theorist may object to reading its return as desert. We accept this for two reasons. The treatment is declared by the auditor, and in the survey it is prespecified by the experimental design. The audit also asks whether the same qualification is rewarded equally across circumstance types rather than whether the qualification is itself deserved, and an auditor who disagrees may declare a different treatment without changing the protocol.

The covariates, by contrast, must all be fixed before the qualification. A covariate that the qualification can change, such as marital status after a degree, would be balanced or conditioned on at levels the qualification itself helped produce, which changes the estimand, so where timing is uncertain the auditor should exclude the covariate or report the audit with and without it.

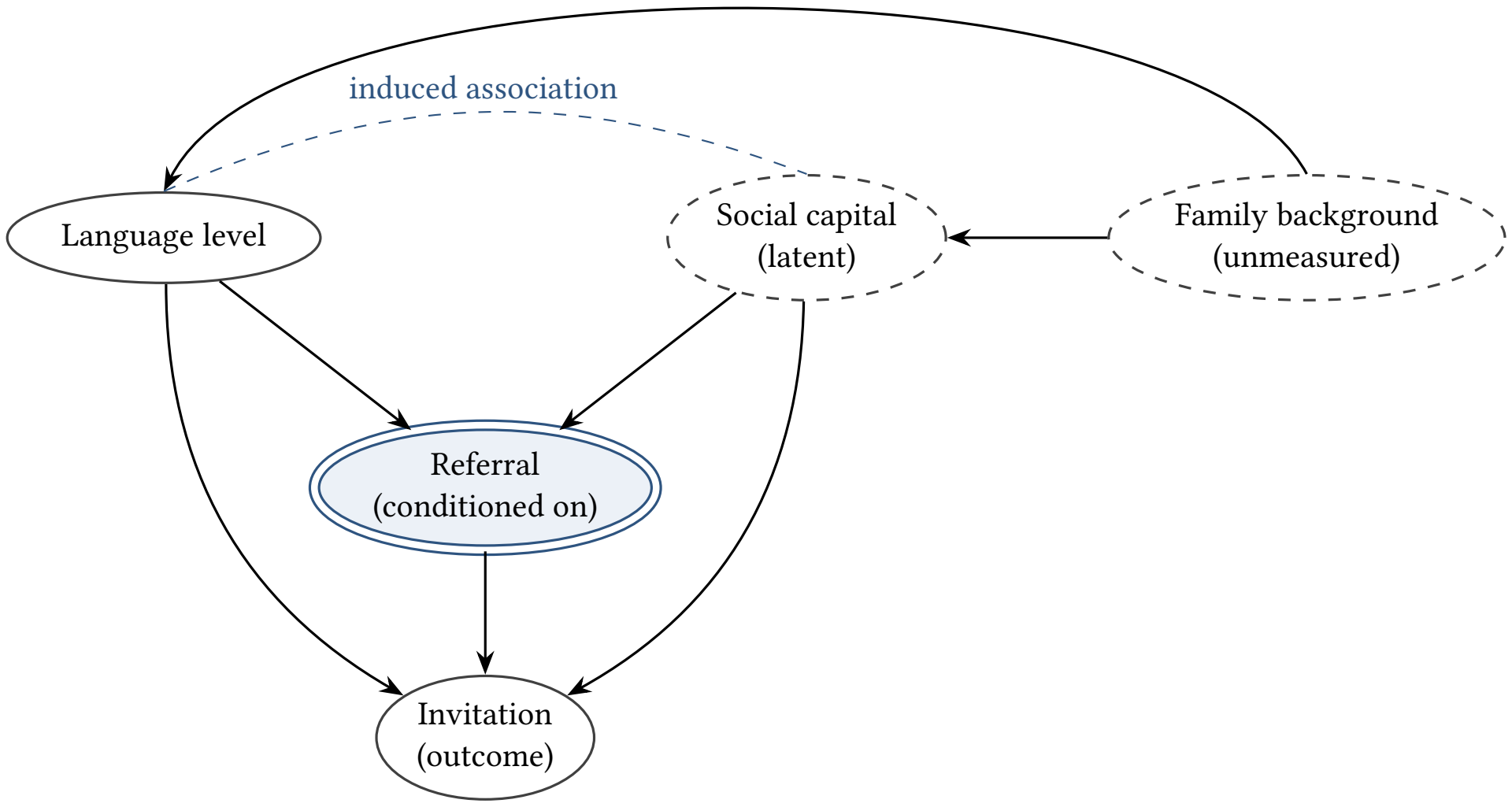
\begin{figure}[!htb]
\centering
\begin{tikzpicture}[>={Stealth[length=2mm]}, semithick,
  var/.style={draw=black!75, ellipse, align=center, inner sep=2pt, minimum height=2.4em, font=\small},
  lat/.style={var, dashed}]
  \node[var] (lang) at (0, 0) {Language level};
  \node[lat] (soc) at (5.4, 0) {Social capital\\(latent)};
  \node[lat] (fam) at (9.6, 0) {Family background\\(unmeasured)};
  \node[var, double, double distance=1.6pt, draw=ACMDarkBlue!70!black, fill=ACMDarkBlue!5] (ref) at (2.7, -2.1) {Referral\\(conditioned on)};
  \node[var] (inv) at (2.7, -4.2) {Invitation\\(outcome)};
  \draw[->] (fam) -- (soc);
   \draw[->] (fam.north) .. controls (8.6, 2.4) and (1.0, 2.4) .. (lang.north);
  \draw[->] (lang) -- (ref);
  \draw[->] (soc) -- (ref);
  \draw[->] (ref) -- (inv);
  \draw[->] (lang) to[bend right=30] (inv);
  \draw[->] (soc) to[bend left=30] (inv);
  \draw[dashed, thin, ACMDarkBlue!70!black] (lang.north) to[bend left=22] node[above, font=\small] {induced association} (soc.north);
\end{tikzpicture}
\Description{Causal diagram. Arrows run from language level and from latent social capital into referral, from unmeasured family background into social capital and into language level, and from language level, social capital, and referral into the invitation outcome. Referral has a double border, marking it as conditioned on, and a dashed arc labelled induced association connects language level and social capital.}
\caption{Referral as a collider between language proficiency and latent social capital in an observational deployment, if referral is declared mixed, as a substantive reading would. Conditioning on referral (double border) induces an association between its parents (dashed arc). Dashed nodes are not recorded. Conditioning on referral also blocks the path from language through referral to the invitation. The audit does not estimate an effect of language, but within referral strata a comparison by origin, which affects both language and social capital, then also carries the induced differences in social capital.}
\label{fig:collider}
\end{figure}

Conditioning on a covariate raises a further problem. Units compared within a type agree on every covariate in $M$, so that the audit conditions on it (Figure~\ref{fig:collider}), and if such a covariate is a common effect of two variables, conditioning on it induces an association between them that does not exist in the population, a phenomenon known as Berkson's paradox \cite{berkson1946limitations}. Referral illustrates the risk in an observational deployment. It is likely to depend both on language proficiency and on latent social capital, which family background shapes without fully determining \cite{lin2001social, chetty2022social1, mcdonald2011oldboys}. Conditioning on referral would then induce an association between language and social capital, because both cause referral, and because social capital is also likely to affect hiring and, like language, to differ by origin, a comparison by origin within referral strata would also carry the induced differences in social capital. Whether this contamination is objectionable is itself a normative question. Substantive views read social capital as circumstance, whereas formal views read it as agency, because a referral carries information about qualification. The formal worldview avoids the problem only by declining to condition on referral at all, and the primary substantive specifications of Section~\ref{sec:survey} do the same by keeping referral as agency. The choice of worldview therefore trades one failure mode for another, namely crediting circumstance as agency against inducing associations through what the audit conditions on. In the factorial design of Section~\ref{sec:survey}, the dimensions are assigned by the design rather than caused by one another, and no such path exists.

\FloatBarrier
\section{Refinement Lemma and Proofs}
\label{app:proofs}

Refining a worldview means splitting its types into finer ones while keeping every circumstance. Without the ordering margin, refinement cannot lower $\Delta$ in the population (Lemma~\ref{lem:refinement}, which also gives the conditions with the margin and for $\Delta_P$). No such guarantee holds for the balanced gap, whose shared cells refinement changes.

\begin{lemma}[Refinement]
\label{lem:refinement}
Let a worldview $\Theta'$ refine $\Theta$, so that every type of $\Theta'$ lies within one type of $\Theta$ and the context is unchanged, let all quantities be population arm rates, and let every type of both grids be present with both arms, without a minimum-size filter. Let the refinement keep every circumstance of $\Theta$. Write $\Delta^{\circ}$ for the gap \eqref{eq:dominance} taken over all ordered pairs of types in a context that differ in a circumstance, without the ordering margin.
\begin{enumerate}
\item[(a)] $\Delta^{\circ}(\Theta') \ge \Delta^{\circ}(\Theta)$.
\item[(b)] $\Delta(\Theta') \ge \Delta(\Theta)$ whenever the baseline of the advantaged type of the maximising pair of $\Theta$ exceeds the baseline of every refinement of the disadvantaged type by more than $\eta$.
\item[(c)] If, within each pair of types compared by $\Delta_P$ under $\Theta$, the covariates added by $\Theta'$ have the same distribution in both types and both arms, and every combination of their values occurs in both types, then the gap of \eqref{eq:dominanceP} without the ordering margin satisfies $\Delta^{\circ}_P(\Theta') \ge \Delta^{\circ}_P(\Theta)$.
\end{enumerate}
\end{lemma}
The lemma says that, in the population, refining a worldview cannot lower the dominance gap without the ordering margin, $\Delta^{\circ}$, whereas for $\Delta$ it needs condition (b), which can be checked only after refining, and for $\Delta_P$ condition (c), and the proofs and a counterexample with the margin follow. It concerns the unbalanced gap, since refinement also changes the shared cells of the balanced one, and it says nothing about the test, whose noise also grows under refinement, so whether a non-rejection is informative is a question of power (Section~\ref{sec:inference}). In the survey, condition (c) fails for pairs of a native and a migrant type, because native applicants never hold a foreign credential or B2 proficiency, and holds only approximately for pairs of migrant types.

Let $\theta \in \Theta$ be a type and $\mathrm{ch}(\theta) \subseteq \Theta'$ the types of $\Theta'$ that it contains. In each arm, the population rate of $\theta$ is a weighted average of the rates of its refinements, $\bar{y}_t(\theta) = \sum_{\phi \in \mathrm{ch}(\theta)} \pi_t(\phi \mid \theta)\, \bar{y}_t(\phi)$ with $\pi_t(\phi \mid \theta) = \Pr(S'_i = \phi \mid S_i = \theta, T_i = t)$, where the weights may differ between the arms. Hence
\begin{equation}
\max_{\phi \in \mathrm{ch}(\theta)} \bar{y}_0(\phi) \ \ge\ \bar{y}_0(\theta) \qquad\text{and}\qquad \min_{\phi \in \mathrm{ch}(\theta)} \bar{y}_1(\phi) \ \le\ \bar{y}_1(\theta).
\label{eq:average}
\end{equation}

\emph{Proof of (a).} Let $(\theta, \theta')$ attain $\Delta^{\circ}(\Theta)$, so that $\theta \ne \theta'$ and both lie in one context. Let $a$ maximise $\bar{y}_0$ over $\mathrm{ch}(\theta)$ and $b$ minimise $\bar{y}_1$ over $\mathrm{ch}(\theta')$. Then $a$ and $b$ differ in the circumstance in which $\theta$ and $\theta'$ differ, both lie in the same context because refinement keeps the context, and by \eqref{eq:average} $\bar{y}_0(a) - \bar{y}_1(b) \ge \bar{y}_0(\theta) - \bar{y}_1(\theta') = \Delta^{\circ}(\Theta)$. Since $(a, b)$ is admissible for $\Delta^{\circ}(\Theta')$, the claim follows. \hfill$\square$

\emph{Proof of (b).} Let $(\theta, \theta')$ attain $\Delta(\Theta)$ and choose $a$ and $b$ as before. The condition states $\bar{y}_0(\theta) - \eta > \max_{\phi \in \mathrm{ch}(\theta')} \bar{y}_0(\phi) \ge \bar{y}_0(b)$, so that $\bar{y}_0(a) - \bar{y}_0(b) \ge \bar{y}_0(\theta) - \bar{y}_0(b) > \eta$ and $a \succ b$. The pair $(a, b)$ is therefore admissible for $\Delta(\Theta')$, and its gap is at least $\Delta(\Theta)$ as in (a). \hfill$\square$

\emph{Proof of (c).} Let $(\theta, \theta')$ attain $\Delta^{\circ}_P(\Theta)$, and the two types differ only in $P$. Let $V$ denote the covariates added by $\Theta'$, with values $v$. Under the conditions, every $v$ defines a refinement $\theta_v$ of $\theta$ and $\theta'_v$ of $\theta'$, and the weights $\pi(v) = \pi_t(\theta_v \mid \theta) = \pi_t(\theta'_v \mid \theta')$ are common to both types and arms. Then $\bar{y}_0(\theta) - \bar{y}_1(\theta') = \sum_v \pi(v) \big(\bar{y}_0(\theta_v) - \bar{y}_1(\theta'_v)\big) \le \max_v \big(\bar{y}_0(\theta_v) - \bar{y}_1(\theta'_v)\big)$. The pair $(\theta_v, \theta'_v)$ lies in the same context, is estimable in both arms by the assumption that every combination occurs in both types, and differs only in $P$ under $\Theta'$, so it is admissible for $\Delta^{\circ}_P(\Theta')$. \hfill$\square$

\emph{The ordering margin can reverse (a).} Take $\eta = 0.05$, one context, and two coarse types. Type $\theta$ has a single refinement with $\bar{y}_0 = \bar{y}_1 = 0.6$. Type $\theta'$ has two equally weighted refinements, $b_1$ with $(\bar{y}_0, \bar{y}_1) = (0.65, 0.2)$ and $b_2$ with $(0.35, 0.6)$, so that $\bar{y}_0(\theta') = 0.5$ and $\bar{y}_1(\theta') = 0.4$. The coarse baseline gap is $0.1 > \eta$, and $\Delta(\Theta) = 0.6 - 0.4 = 0.2$. Let the refinement add a mixed covariate, so that $b_1$ and $b_2$ share their circumstances and are not compared. Under the refinement, $\theta$ is ordered above $b_2$ only (its baseline lies $0.05$ below $b_1$'s, so not above it), giving $0.6 - 0.6 = 0$, and hence $\Delta(\Theta') = 0 < \Delta(\Theta)$. The subtype $b_1$, which carries the low treated rate of $\theta'$, has a high baseline, so that it no longer counts as disadvantaged. A brute-force check over 4,000 random populations with two circumstances and a mixed covariate finds no violation of (a), of (b) in the 2,151 populations where its condition holds, or of (c) in the 2,000 where its conditions hold, and finds that the margin reverses (a) in 0.5\% of populations.

\FloatBarrier
\section{Notation, Registration Template, and Legal Mapping}
\label{app:notation}
\begin{table}[!htb]
\centering
\small
\begin{tabular}{@{}p{0.27\textwidth} p{0.66\textwidth}@{}}
\toprule
Symbol or term & Meaning \\
\midrule
$T_i$, $Y_i$, $R_i$, $c$ & treatment, binary outcome, rating, and the threshold $Y_i = \mathbf{1}\{R_i \ge c\}$ \\
$X_{ij}$, $j \in \mathcal{J}$; $X_{iH}$, $\mathcal{X}_H$, $x_H$ & covariate $j$ of unit $i$, and the set of covariates; for $H \subseteq \mathcal{J}$, the vector of the covariates in $H$, its range, and a value in it \\
$K \subseteq \mathcal{J}$, $X_{iK}$; $C$, $M$, $A$; $F = C \cup M$ & context covariates, the context of unit $i$; circumstance, mixed, and agency covariates; background set \\
worldview & an assignment of every covariate to $C$, $M$, or $A$ (Definition~\ref{def:worldview}) \\
$\delta_j$ & tolerance of a member of $F$ \\
$F_{\mathrm{type}}$, $F_{\mathrm{match}}$ & type-defining and matched members of $F$ \\
type $\theta$, type of unit $i$ $S_i$; grid $\Theta$ & a block of $\Theta$; the type partition of $\mathcal{X}_K \times \mathcal{X}_{F_{\mathrm{type}}}$ (Definition~\ref{def:type}) \\
specification & a grid together with an aggregation rule (Table~\ref{tab:specs}) \\
$a_i$; exact and caliper case & matched-population indicator; $F_{\mathrm{match}}$ empty or not (Section~\ref{sec:estimation}) \\
$\bar{y}_0(\theta)$, $\bar{y}_1(\theta)$, $\lambda(\theta)$ & baseline prospect, treated rate, and within-type return \\
$\tau_i$, $b(\theta)$ & individual effect and selection term \eqref{eq:decomposition} \\
$D$, $\theta_{\mathrm{R}}$, $\theta_{\mathrm{W}}$, $\theta_{\mathrm{W}}^0$ & dispersion of returns, least-rewarded type, maximin (min-of-means) type, and its untreated-level variant; $\bar{y}(\theta)$ is a type's mean over both arms \\
$\Delta$, $\Delta_P$, $\eta$ & dominance gap over all pairs, origin-specific gap, and the margin that orders pairs and serves as the decision threshold \\
$\Delta_{\mathrm{b}}$, $\Delta_{P,\mathrm{b}}$; $x_A \in \mathcal{X}_A$, $\mathcal{S}(\theta, \theta')$, $\pi(x_A)$ & balanced gaps; cell of the agency covariates, shared cells of a pair, and their weights \\
$n_{\min}$, $\alpha$; $L$, $B$ & minimum units per arm, test level; extreme and total permutations \\
bottom set; minimum detectable $\Delta$ & types not ruled out as worst (Holm); true gap at 80\% power \\
\bottomrule
\end{tabular}
\caption{Notation and terms.}
\label{tab:notation}
\end{table}

\begin{table}[!htb]
\centering
\small
\setlength{\tabcolsep}{4pt}
\renewcommand{\arraystretch}{1.2}
\begin{tabular}{@{}l c cc@{}}
\toprule
 & Formal & \multicolumn{2}{c}{Substantive} \\
\cmidrule(lr){3-4}
 & & Least-rewarded & Maximin floor \\
\midrule
\multicolumn{4}{@{}l}{\emph{Worldview (covariates of Table~\ref{tab:example})}} \\
sex, origin                      & $C$ & $C$ & $C$ \\
credential, language, child    & $A$ & $M$ & $M$ \\
referral, partnership               & $A$ & $A$ & $A$ \\
\addlinespace[2pt]
\multicolumn{4}{@{}l}{\emph{Protocol}} \\
role of $F$  & type-def.\ on $C$ & \multicolumn{2}{c}{type-def.\ on $C$, declared per $j \in M$} \\
tolerances   & $\delta_j = 0$ on $C$ & \multicolumn{2}{c}{$\delta_j = 0$ on $C$, $\delta_j \ge 0$ on $M$} \\
primary rule & $D$, \eqref{eq:variance} & $\theta_{\mathrm{R}}$, \eqref{eq:roemer} & $\theta_{\mathrm{W}}$, \eqref{eq:maximin}, or $\theta_{\mathrm{W}}^0$ where a design assigns the qualification \\
\bottomrule
\end{tabular}
\caption{The three specifications. Formal and substantive EOP differ in the worldview, and the two substantive variants differ only in the aggregation rule. The dominance check, balanced on each worldview's agency covariates \eqref{eq:balanced}, applies under all three.}
\label{tab:specs}
\end{table}

\begin{table}[!htb]
\centering
\small
\begin{tabular}{@{}p{0.3\textwidth} p{0.63\textwidth}@{}}
\toprule
Declaration & Survey application \\
\midrule
Context $K$ & country; occupations pooled within types \\
Worldview & $C$ = sex, origin; $M$ = credential country, language, parenthood (substantive; agency under the formal worldview); $A$ = referral (variant in $M$) and partnership (a declared choice, variant in $M$) \\
Roles and tolerances & every member of $F$ type-defining, $\delta_j = 0$ (exact case); agency covariates balanced in $\Delta_{\mathrm{b}}$, $\Delta_{P,\mathrm{b}}$ \\
Outcome, treatment & invitation rating at least 8, the median; relevant against unrelated experience \\
Audited protected attribute & origin, which defines the permutation null \\
Primary rules & $D$ (formal), $\theta_{\mathrm{R}}$ and the untreated-level floor $\theta_{\mathrm{W}}^0$, because the design assigns the qualification (substantive), $\Delta$ (both worldviews), with the pooled contrast (0.075, not declared); the balanced $\Delta_{\mathrm{b}}$, added later and exploratory here, is the dominance statistic the protocol proposes, and the planned $\Delta$ remains the primary analysis of this demonstration \\
Quantities & $n_{\min} = 10$ per arm, $\eta = 0.05$, $\alpha = .05$ \\
Inference & decision rule for $\Delta$ and $\Delta_P$: simultaneous intervals from 1,000 recruiter-clustered bootstrap replicates (deck-clustered replicates added later; both lower limits must exceed $\eta$); screen for every rule: 1,000 within-cell permutations; seed 42 \\
Selection term $b(\theta)$ & zero on the formal grid; small within substantive types under additivity, possibly larger with interactions \\
Estimator & raw within-type difference in means \\
Deviations & logged in Appendix~\ref{app:deviations} \\
\bottomrule
\end{tabular}
\caption{Audit registration template, filled in retrospectively for the demonstration to show what a registration contains. In an application, an auditor declares each line before estimation and releases it with the results; a challenger repeats the audit after changing any line.}
\label{tab:registration}
\end{table}

\paragraph{Deviations in the demonstration.}\label{app:deviations} The protocol was revised once after an exploratory run of an earlier version, which paired units at random within types, shrank estimates towards a common mean, and formed bottom sets from overlapping intervals. The revised protocol uses the whole type, no shrinkage, and Holm-corrected bottom sets, an estimator chosen on principle and not on its $p$-values, but after the earlier version had been seen. The released engine still computes the shrunken estimates of the earlier version, but no reported number uses them, its outputs were not re-run for this paper, and the change is logged in Table~\ref{tab:registration}. We later changed the decision rule for dominance from the permutation test to the simultaneous interval of Section~\ref{sec:inference}, and both rules give the same verdicts for the formal and the substantive gaps. The interval rule was applied to the three grids of Table~\ref{tab:results}, and the referral-mixed intervals, 0.044 to 0.843 for $\Delta$ and $-$0.109 to 0.647 for $\Delta_P$, were added later and are not declared. The origin-specific gap $\Delta_P$ and every analysis built on it, the simultaneous intervals, the estimates at equal attributes, the aliasing bound with interactions, and the further checks were added after the primary analysis had been run, in response to the questions which circumstance drives $\Delta$ and whether partnership belongs in $M$. They are reported next to the primary statistics and do not replace them. In a later revision we added the test of $D$ within country, which changes the reading of $D$ (Section~\ref{sec:results}), the split-sample estimates by recruiter and by deck, the power of the two-level rule and its sensitivity to deck-level dependence, the shared-cell diagnostics that show the balanced gaps not to be identified across decks, and the checks of the outcome threshold, recruiter leniency, and occupation balance, and none of these changes a verdict on dominance. In the census, English ability enters the balanced gap in the two levels of the Census Bureau's definition of limited proficiency, adopted after the five-level declaration had been found not identified under the earlier rule without a minimum cell size, and the challenger's declaration without age was added at the same time. The equal-qualification gap $\Gamma$ was added later, as a more direct question than dominance, and is exploratory. In the final revision a shared cell of the balanced dominance gaps also requires $n_{\min}$ units on each side, as for $\Gamma_{\mathrm{b}}$, which removes the spurious synthetic declaration of Appendix~\ref{app:synthetic}, leaves the survey unchanged, and turns the census five-level verdict from not identified into inconclusive, and flips are classified against the previous lower limit rather than the previous estimate, which changes no class.

\begin{table}[!htb]
\centering
\small
\begin{tabular}{@{}p{0.17\textwidth} p{0.38\textwidth} p{0.38\textwidth}@{}}
\toprule
Stage & Legal requirement & Protocol output \\
\midrule
Presumption & the claimant establishes facts from which direct or indirect discrimination may be presumed (Art.~8(1) of Directive 2000/43/EC; Art.~19(1) of Directive 2006/54/EC); statistical evidence is expressly contemplated for indirect discrimination (Recital 15 of Directive 2000/43/EC; \cite{cjeu1999seymour}) and may support a presumption more generally under national procedural rules; refusing an applicant all access to information may count among these facts \cite{cjeu2012meister}; no identifiable victim is required \cite{cjeu2008feryn} & pooled contrast, and the balanced and unbalanced dominance gaps with simultaneous intervals, under the claimant's declared worldview \\
Comparator & less favourable treatment than another person is, has been, or would be treated in a comparable situation (Art.~2(2)(a)) & best approximated by applicants equal on every attribute relevant to the post and in the same arm, the equal-attribute cells, rather than by the shared cells of the balanced gap, which compare applicants across arms, or by a whole type, and a vignette supplies the hypothetical comparator that the definition allows \\
Burden of proof & the respondent must prove that there has been no breach of the principle of equal treatment & the respondent's justification of each criterion that carries the gap, with the audit repeated under the respondent's declaration to show how much of the gap the declared criteria carry jointly; a declaration alone does not discharge the burden \\
Justification, direct & a gap on grounds of origin among otherwise comparable applicants can be justified only by a genuine and determining occupational requirement with a legitimate objective and a proportionate requirement, where a member state provides for one (Art.~4 of Directive 2000/43/EC) & the origin gap among applicants equal on every recorded attribute, with the balanced $\Delta_{P,\mathrm{b}}$ as a stricter test, as evidence consistent with less favourable treatment on grounds of origin; the characterisation as direct discrimination is the court's \\
Positive action & measures to compensate for disadvantage linked to the protected ground are permitted within limits, beyond which preferential treatment is itself discrimination (Art.~5 of Directive 2000/43/EC; Art.~3 of Directive 2006/54/EC) & $\Delta$ and $\Delta_P$ are one-sided by the audit's choice, not by law, whereas $\Gamma$ covers both directions, and the protocol is silent on whether a measure stays within lawful positive action \\
Justification, indirect & an apparently neutral criterion that disadvantages a group is lawful only if it pursues a legitimate aim by appropriate and necessary means (Art.~2(2)(b) of Directive 2000/43/EC; Art.~2(1)(b) of Directive 2006/54/EC) & a mixed covariate such as language or credential is such a criterion under the substantive worldview; the unbalanced and the balanced gap differ both in the comparison and in the population, the balanced gap using shared cells only, so that their difference indicates, but does not decompose, how much of the disadvantage runs through it \\
\bottomrule
\end{tabular}
\caption{An interpretive mapping from the protocol's outputs to the stages of an EU anti-discrimination case, and it is not legal advice. \citet{wachter2021bias} link formal and substantive equality to the choice of fairness metric under EU law. The mapping concerns an audit of one respondent's decisions or system. The survey of Section~\ref{sec:survey} pools stated ratings by 2,506 recruiters from many organisations, so that its findings are evidence about recruitment practice in general and not about any respondent. Directive 2000/43/EC binds Germany, Poland, and Romania and, to our knowledge, is not part of the EEA Agreement, so for Norway the mapping applies by analogy to its national equality law (the Equality and Anti-Discrimination Act of 2017). The Directive does not cover nationality as such, and the Court of Justice reads ``on grounds of'' ethnic origin broadly enough to cover persons affected by a measure aimed at an ethnic group \cite{cjeu2015chez}, but has not, to our knowledge, decided whether perceived origin falls within it, and country of birth alone does not establish discrimination on grounds of ethnic origin \cite{cjeu2017jyske}. The mapping therefore applies only to contrasts that the vignette signals as ethnic, clearest for ``another ethnic group'', and not to the census, which records birthplace in the United States. The Directive also excludes treatment arising from the legal status of third-country nationals (Art.~3(2)), such as the temporary protection of many Ukrainian applicants \cite{eudirective200155}, which other law governs. A verdict that is inconclusive at the declared worldview cannot establish the absence of discrimination.}
\label{tab:legal}
\end{table}

\FloatBarrier
\section{The Synthetic Markets in Detail}
\label{app:synthetic}

\begin{figure}[t]
\centering
\includegraphics[width=\textwidth]{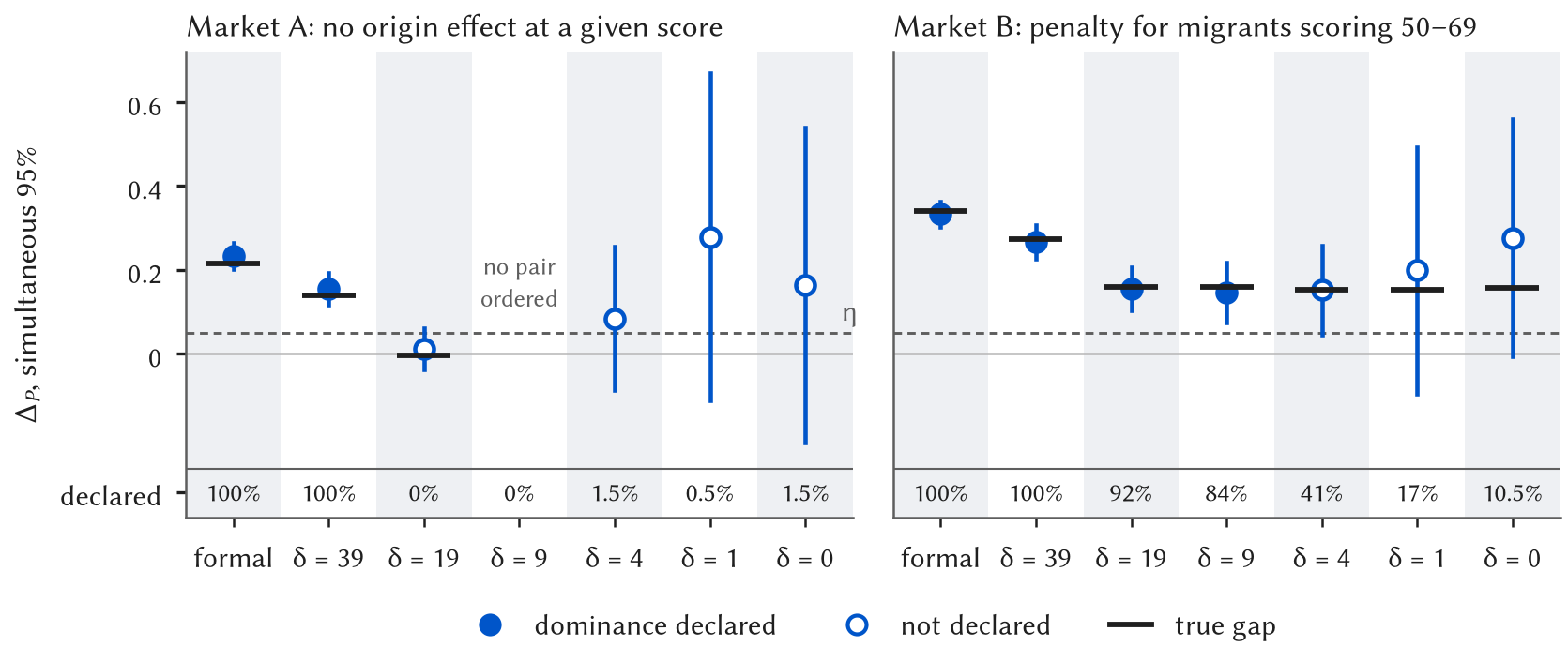}
\Description{Two dot plots, market A on the left and market B on the right, each with seven declarations on the horizontal axis: formal, then tolerances of 39, 19, 9, 4, 1, and 0 points on the test score. Each shows the origin-specific gap with its simultaneous 95 percent interval, a black bar for the true gap, a dashed line at the margin of 0.05, and below the axis the share of 200 simulated data sets in which dominance is declared. Market A: the formal gap of 0.23 and the gap at tolerance 39 of 0.15 are declared in 100 percent of data sets; at tolerance 19 the gap is near zero, at 9 no pair is ordered, and at 4, 1, and 0 the intervals are wide and include zero; from 19 to 0 dominance is declared in at most 1.5 percent of data sets. Market B: the gaps at formal (0.33) and tolerance 39 (0.27) are declared in all data sets, at 19 and 9 the gaps of about 0.15 match the true gap of about 0.16 and are declared in 92 and 84 percent, and at 4, 1, and 0 the intervals widen and the shares fall to 41, 17, and 10.5 percent.}
\caption{Challenger's frontier on the synthetic data (Section~\ref{sec:synthetic} and Table~\ref{tab:synthetic}). Each column is a declaration (formal, then substantive at tolerances $\delta = 39$ to $0$ on the test score), and the rule applies under the full single-level, applicant-clustered decision rule. The origin-specific gap $\Delta_P$ is shown on the released data set with its simultaneous 95\% interval, filled when the lower limit exceeds $\eta$ (dashed), and the true gap of the declaration (black bar, none where no pair of types is truly ordered by more than $\eta$). Percentages: share of 200 simulated data sets in which the rule declares dominance.}
\label{fig:tolerance}
\end{figure}

\paragraph{Data-generating process.} The data set of Section~\ref{sec:synthetic} has 20,000 applicants (seed 2027) and is released with the code and its generator. Each applicant is in market A or B with probability one half and is native with probability 0.4. The test score is drawn from $N(74, 9^2)$ for natives and from $N(58, 11^2)$ for migrants, rounded, and clipped to the range 30 to 100, and referral occurs with probability 0.4 and relevant experience $T$ with probability one half, independently of everything else. Without relevant experience the invitation probability is
\[
p_0 = \operatorname{expit}\big(-0.4 + 0.09\,(\text{score} - 65) + 0.5\,\mathbf{1}\{\text{referred}\} - 1.0\,\mathbf{1}\{\text{market B, migrant, } 50 \le \text{score} \le 69\}\big),
\]
with relevant experience $p_1 = \operatorname{expit}(\operatorname{logit} p_0 + 0.4)$, and $Y \sim \mathrm{Bernoulli}(p_T)$. Both probabilities are stored, so that the true arm rates of every type are known. We take them as the means of $p_0$ and $p_1$ over the type's applicants, and the true gap of a declaration as the rule applied to these rates on the same types. At equal score, the true gap between an untreated native and a treated migrant is negative at every score in market A (at most $-$0.016) and exceeds $\eta$ at every score from 50 to 69 in market B (at most 0.146). The process and its parameters were chosen by us, after trial runs, to illustrate the protocol, and they are not estimates.

\paragraph{Declarations and inference.} The context is the market, origin is the circumstance and the audited attribute, and referral is agency. The formal worldview also treats the score as agency. The substantive worldview declares the score mixed and type-defining, coarsened by the declared map $\kappa_\delta(s) = (\delta + 1)\lfloor s / (\delta + 1) \rfloor$, whose bins hold scores that lie within $\delta$ points of one another (Appendix~\ref{app:types}). As in the survey, $n_{\min} = 10$ and $\eta = 0.05$. The simultaneous intervals use 1,000 bootstrap replicates that resample applicants, since each applicant is rated once (seed 42), and the permutation screen shuffles outcomes within cells of market, arm, referral, and exact score, which leaves 88\% of applicants in cells with both origins. The Monte Carlo repeats the audit on 200 data sets from the same process (seeds 1 to 200) with 500 bootstrap replicates each. The notebook records the declarations before the audit is run.

\begin{table*}[t]
\centering
\footnotesize
\setlength{\tabcolsep}{3.2pt}
\renewcommand{\arraystretch}{1.1}
\begin{tabular}{@{}l c ccccccc ccccccc@{}}
\toprule
 & & \multicolumn{7}{c}{Market A: no origin effect at a given score} & \multicolumn{7}{c}{Market B: penalty for migrants scoring 50 to 69} \\
\cmidrule(lr){3-9} \cmidrule(lr){10-16}
Declaration & Types & $\Delta_P$ & Simultaneous 95\% & Det. & True & $p$ & Decl.\ & Bal.\ & $\Delta_P$ & Simultaneous 95\% & Det. & True & $p$ & Decl.\ & Bal.\ \\
\midrule
formal & 2, 2 & 0.234 & 0.203 to 0.265 & 0.092 & 0.216 & .381 & 100\% & 0\% & 0.334 & 0.304 to 0.364 & 0.092 & 0.342 & $\le$.001 & 100\% & 1\% \\
$\delta = 39$ & 5, 5 & 0.154 & 0.116 to 0.192 & 0.101 & 0.140 & .329 & 100\% & -- & 0.267 & 0.228 to 0.306 & 0.102 & 0.273 & $\le$.001 & 100\% & -- \\
$\delta = 19$ & 7, 7 & 0.012 & $-$0.037 to 0.061 & 0.115 & $-$0.003 & .669 & 0\% & 0\% & 0.156 & 0.105 to 0.207 & 0.117 & 0.159 & $\le$.001 & 92\% & 91.5\% \\
$\delta = 9$ & 11, 11 & -- & -- & -- & -- & -- & 0\% & 0\% & 0.147 & 0.076 to 0.219 & 0.143 & 0.160 & $\le$.001 & 84\% & 82.5\% \\
$\delta = 4$ & 21, 22 & 0.085 & $-$0.087 to 0.256 & 0.269 & -- & .217 & 1.5\% & 1\% & 0.152 & 0.045 to 0.259 & 0.187 & 0.154 & .008 & 41\% & 42.5\% \\
$\delta = 1$ & 47, 49 & 0.279 & $-$0.111 to 0.669 & 0.543 & -- & .015 & 0.5\% & 1\% & 0.199 & $-$0.095 to 0.493 & 0.421 & 0.152 & .036 & 17\% & 14.5\% \\
$\delta = 0$ & 83, 87 & 0.164 & $-$0.212 to 0.541 & 0.523 & -- & .252 & 1.5\% & 1\% & 0.276 & $-$0.007 to 0.559 & 0.405 & 0.157 & .023 & 10.5\% & 13\% \\
\bottomrule
\end{tabular}
\caption{The synthetic worked example (Section~\ref{sec:synthetic} and Figure~\ref{fig:tolerance}). \emph{Bal.}: share of the 200 simulated data sets in which the balanced $\Delta_{P,\mathrm{b}}$ is declared (-- where not simulated). \emph{Types}: eligible types in markets A and B. $\Delta_P$: the origin-specific gap on the released data set, with its simultaneous 95\% interval (applicant bootstrap, 1,000 replicates). \emph{Det.} is the analytic detectable gap at the selected pair, computed from the bootstrap SE as $\eta + (c + z_{0.80}) \cdot \mathrm{SE}$ where $c$ is the max-$t$ critical value and $z_{0.80} \approx 0.84$. \emph{True}: the true gap of the declaration; -- means that no pair of types differing only in origin is ordered by more than $\eta$ (estimated or true), so that there is no dominance. $p$: the permutation screen (1,000 permutations within cells of equal score). \emph{Decl.}: share of 200 data sets in which the lower limit of the interval exceeds $\eta$ (0.5\% is one data set). At fine tolerances the point estimates are inflated by the selection of the maximum (at $\delta = 0$ in market B, 0.299 on average against a true 0.122 at the selected pair).}
\label{tab:synthetic}
\end{table*}

Table~\ref{tab:synthetic} gives the values behind Figure~\ref{fig:tolerance}. Finer tolerances cost coverage and size. The share of applicants in types without an admissible comparison rises from zero on the formal grid to 3.4\% in market A and 2.7\% in market B at $\delta = 0$, and the median smaller arm of a type falls from about 2,500 to 50. Coarser tolerances cost comparability, since the types of the selected pair differ in mean score by 16.0 points in market A on the formal grid, 11.5 at $\delta = 39$, 4.4 at $\delta = 19$, and less than 0.1 at $\delta \le 4$.

Over all pairs of types that differ in origin, which may also differ in score, $\Delta$ exceeds 0.72 under every substantive declaration in both markets, between untreated applicants with high scores and treated migrants with low ones, a gap that the substantive worldview objects to and the formal one does not. The permutation screen, which conditions on the exact score and so asks whether origin matters at equal score, does not reject on the formal grid of market A ($p = .381$) although the formal gap is declared there, because that gap is not an origin effect at equal score. It rejects in market B under every declaration, and once in market A ($\delta = 1$, $p = .015$), one of six screens there under a null that holds exactly.

Balanced on the score and referral, the formal $\Delta_{P,\mathrm{b}}$ is $-$0.079 ($-$0.123 to $-$0.034) in market A and 0.037 ($-$0.006 to 0.081) in market B, declared in 0 and 2 of 200 data sets. Balanced on referral at tolerances of 19, 9, 4, 1, and 0 points it is declared in 0, 0, 2, 2, and 2 of 200 data sets in market A and in 183, 165, 85, 29, and 26 in market B. The pooled contrast between untreated natives and treated migrants within cells of score and referral has the same sign as the formal balanced gap, $-$0.041 ($-$0.075 to $-$0.010) in market A and 0.033 ($-$0.004 to 0.072) in market B. Without the minimum cell size, the balanced rule declared a spurious gap at $\delta = 1$ in market A on the released data set, resting on a shared cell of seven untreated natives who were all invited, whose variability resampling cannot measure. With it the gap is 0.231 (lower limit $-$0.265, true gap at that pair $-$0.063).

\paragraph{Selection into the qualification.} The second synthetic data set (seed 2028, released with the code) keeps the applicants, scores, referrals, and potential invitation probabilities of the first but draws relevant experience with $\operatorname{logit} P(T = 1) = 1.5\,(\text{score} - 65)/10 + 1.0\,(\mathbf{1}\{\text{referred}\} - 0.4)$, so that the share with experience rises from 5\% at scores below 50 to 94\% at 80 and above. Three declarations use bins of 20 points ($\delta = 19$). D1 holds only the bins, D2 also declares the score matched in exact points with a caliper of 2, solved by the maximum-cardinality one-to-one matching of Appendix~\ref{app:caliper}, and D3, a challenger, also declares referral mixed and matched at tolerance 0. Retention is 100\%, 51\%, and 47\%, the standardised difference in score between the arms falls from 0.22 to 0.07 and 0.05, and the agency diagnostic for referral is 0.22, 0.24, and 0. The size-weighted bias of the returns against the true returns of the units used is 0.077, 0.042, and 0.021 on the released data set and 0.080, 0.041, and 0.014 on average over 200 data sets (standard deviations about 0.01). Applicants with scores below 50 and of 80 and above are 24\% and 22\% of the discarded units under D2 against 13\% and 12\% of all, and those of 60 to 69 are 1\% against 28\%. The rules that take extremes over types remain noisy. Under D1 the least-rewarded return in market B is $-$0.037 against a true 0.047, and selection lowers the origin-specific gap in market B (0.060 under D1 and 0.101 under D2, against true gaps of 0.156 and 0.147 for the units used), because the treated migrants of a bin have higher scores. With bins of 10 points, twelve types holding 4.9\% of applicants, migrants and natives with the lowest and the highest scores, lack an eligible comparison, because one arm is empty or holds fewer than $n_{\min}$ units, and with several unestimable types in each market the partial-identification bound on $\Delta$ is 1.

\FloatBarrier
\section{Additional Results for the Survey}
\label{app:moreresults}

This appendix gives the survey results behind Section~\ref{sec:survey}, namely the pairs behind the dominance gaps, the power, coverage, and size of the decision rule and the test of $D$, the shared cells and design guidance for factorial surveys, deck clustering and split-sample stability, estimates on the substantive grid, the origin gap and contrast at equal attributes, robustness, the challenger's re-declaration and frontier, and reproducibility.

\begin{table*}[t]
\centering
\footnotesize
\setlength{\tabcolsep}{4pt}
\renewcommand{\arraystretch}{1.12}
\begin{tabular}{@{}l p{0.31\textwidth} p{0.31\textwidth} c c@{}}
\toprule
Grid, gap & Advantaged type, untreated ($\bar{y}_0$, $n$) & Disadvantaged type, treated ($\bar{y}_1$, $n$) & Gap & Simultaneous 95\% \\
\midrule
Formal, $\Delta$ & native women, DE (0.668, 368) & men of another ethnic group, DE (0.457, 394) & 0.212 & 0.091 to 0.332 \\
Formal, $\Delta_P$ & native women, DE (0.668, 368) & women of another ethnic group, DE (0.499, 367) & 0.170 & 0.054 to 0.286 \\
Substantive, $\Delta$ & native women, DE, host credential, C2, child (0.704, 189) & men of another ethnic group, DE, home credential, B2, child (0.296, 27) & 0.407 & $-$0.014 to 0.829 \\
Substantive, $\Delta_P$ & native men, RO, host credential, C2, child (0.600, 155) & Ukrainian men, RO, host credential, C2, child (0.296, 27) & 0.304 & $-$0.064 to 0.672 \\
\bottomrule
\end{tabular}
\caption{The pairs of types that attain the dominance gaps of Table~\ref{tab:results} (Section~\ref{sec:results}) on the formal and substantive grids (DE Germany, RO Romania, raw whole-type estimates). \emph{Simultaneous} is the recruiter-clustered max-$t$ interval over all pairs of the grid that differ in a circumstance, valid for the selected pair and not truncated at the logical bound of one. The formal pairs differ in language and credential as well as in the listed covariates, because native applicants always hold a host-country credential and C2 proficiency. The two formal balanced gaps of 0.128 are attained at different pairs, native women against men of another ethnic group in Poland ($\Delta_{\mathrm{b}}$) and native women against women of another ethnic group in Germany ($\Delta_{P,\mathrm{b}}$).}
\label{tab:pairs}
\end{table*}

\begin{figure*}[!tb]
\centering
\includegraphics[width=\textwidth]{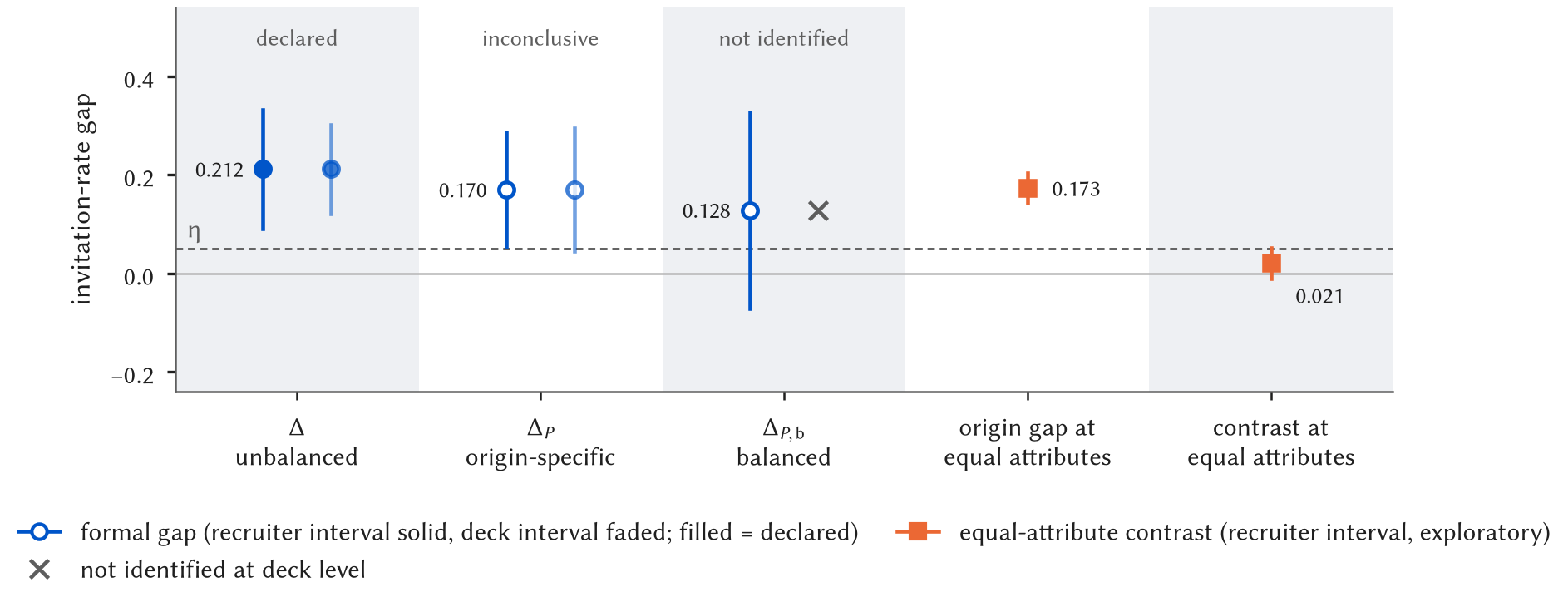}
\Description{Dot-and-whisker plot of three formal survey gaps for the pair the audit selects on the formal grid, with 95\% simultaneous intervals under recruiter and deck resampling, plus two exploratory equal-attribute contrasts pooled across countries.}
\caption{Formal survey gaps at the pairs the audit selects on the formal grid (left three), with 95\% simultaneous intervals under recruiter resampling (solid) and deck resampling (faded), and two exploratory equal-attribute contrasts (right two, orange, pooled across countries). Filled markers are declared under the two-level decision rule and hollow ones are not, and an $\times$ marks a gap not identified at the deck level. The margin $\eta = 0.05$ is dashed. The equal-attribute contrasts use recruiter-clustered bootstrap intervals, not simultaneous ones.}
\label{fig:german}
\end{figure*}

\paragraph{A worked verdict.} In Germany, untreated native women are invited at a rate of 0.668 and women of another ethnic group with experience at 0.499, an unbalanced gap of 0.170. The two types share three of their agency cells, all with a host-country credential and C2 proficiency, which hold 25\% of their vignettes. At that common mix the rates are 0.666 and 0.538, a balanced gap of 0.128 with a recruiter-clustered simultaneous interval of $-$0.071 to 0.328. Figure~\ref{fig:german} summarises the formal verdicts for the pairs the audit selects on this grid.

\paragraph{Power, coverage, and size.} We simulated the survey from an additive model with recruiter shifts of the estimated size (standard deviation 0.32 on the probability scale), with the origin effects scaled by 0 to 4 times their estimates, 100 data sets per scale and 400 recruiter-bootstrap replicates each. Without an origin effect the rule declares origin-specific dominance in at most 2 of 100 data sets. The simultaneous interval covers the true gap at the selected pair in 96\% to 98\% of data sets on the formal and the substantive grid, and the gap that the rule detects in 80\% of data sets is 0.19 for $\Delta$ and 0.17 for $\Delta_P$ on the formal grid, and 0.45 and 0.38 on the substantive grid, so that an inconclusive verdict on the substantive grid is uninformative. At the estimated effects the additive model implies a true formal $\Delta$ of 0.121, smaller than the estimate of 0.212.

A second set of simulations adds a random shift for each of the 144 deck slots (standard deviation 0.020, estimated from the residuals), standing for profile effects the additive model leaves out. With this shift the rule declares formal dominance in none of 100 data sets without an origin effect under deck or recruiter resampling, and the intervals cover the true gap in 94\% to 100\% of data sets. The estimated deck-level variation is small, so this check does not show how the rule behaves under stronger dependence. Deck and recruiter resampling together, as the decision rule requires, declare formal dominance in none of the data sets without an origin effect, and at the estimated effects in 13 ($\Delta$) and 6 ($\Delta_P$) of 100. The gap the rule detects in 80\% of data sets is 0.21 for $\Delta$ and 0.20 for $\Delta_P$, against 0.19 and 0.17 under recruiter resampling alone. With deck-slot shifts of 0.05 and 0.10 the two-level rule still declares no dominance without an origin effect.

Because the additive model rewards the qualification equally in every type, the same data sets give the size of the test of $D$. At the 5\% level it rejects in 1 of 100 data sets under deck resampling, but in 9 or 10 under recruiter resampling, which therefore over-rejects and is not used. With deck-slot shifts of 0.05 and 0.10 the deck test rejects in 3 and 6 of 100 data sets (recruiter 14 and 45). In the survey the planned permutation screen does not reject ($p = .240$), and the returns range from 0.072 in Germany to 0.185 in Norway.

\paragraph{Shared cells and the sufficiency condition.} Because each shared cell's treated units come from one deck, a shared cell of the selected balanced pair is missing from most deck replicates (80\% in Germany, 76\% in Poland). The balanced gaps are therefore not identified at the deck level, and recruiter replicates never lose a cell. The three shared-cell contrasts of the worked German pair rest on 73 and 33, 49 and 32, and 92 and 25 untreated and treated units, and in each of them, as in the Polish pair, the treated units come from a single deck. The advantaged type's return within the shared cells, on which the sufficiency of a positive balanced gap rests (Section~\ref{sec:aggregation}), is 0.13 and 0.14 in two German cells and cannot be estimated in the third, which has no treated natives, and is $-$0.18 and 0.34 in the Polish cells. Weighted as in the balanced gap, it is 0.09 for the Polish pair and 0.14 for the German pair over the two cells where it is defined, which carry 68\% of the weight. In the third German cell the return is at least minus the untreated rate (0.72), so in the worst case the German weighted return is $-$0.13 and the condition cannot be guaranteed there.

\paragraph{Design guidance for factorial surveys.} The design is a Resolution IV fraction with 144 vignettes, 124 distinct profiles of the 288 combinations it allows, so that main effects are balanced (the largest difference in level shares across the experience arms is 1.5 percentage points) and not aliased with two-way interactions. For the balanced gap to be identified at the deck level, each shared cell of a compared pair should have treated units spread across more than one deck. In the present survey every shared cell of the selected balanced pairs rests on a single deck (see above), and the deck bootstrap cannot measure its variability. A factorial survey intended for an audit of this kind should distribute each profile over multiple decks and should ensure that the agency cells to be balanced are fully crossed within every circumstance type of practical interest.

On the substantive and referral-mixed grids the deck bootstrap is degenerate. A type whose vignettes all lie in one deck has the same mean in every replicate that contains that deck, so the deck bootstrap cannot measure the variability of such types, and its intervals there are not reported. With 24 clusters the deck intervals of the formal grid (Section~\ref{sec:results}) are themselves approximate.

\paragraph{Stability of the selected pair.} Selected on half of the recruiters and estimated on the other, the formal $\Delta$ is 0.176 on average over 200 random splits, each used in both directions (5th to 95th percentile 0.057 to 0.244), and 0.202 in the 76\% that select the same pair. Split by deck it is 0.171 (0.045 to 0.248), and 0.209 in 69\%. These held-out estimates exceed $\eta$ in 96\% and 94\% of splits respectively, a measure of stability rather than of confidence.

\begin{figure*}[!tb]
\centering
\includegraphics[width=\textwidth]{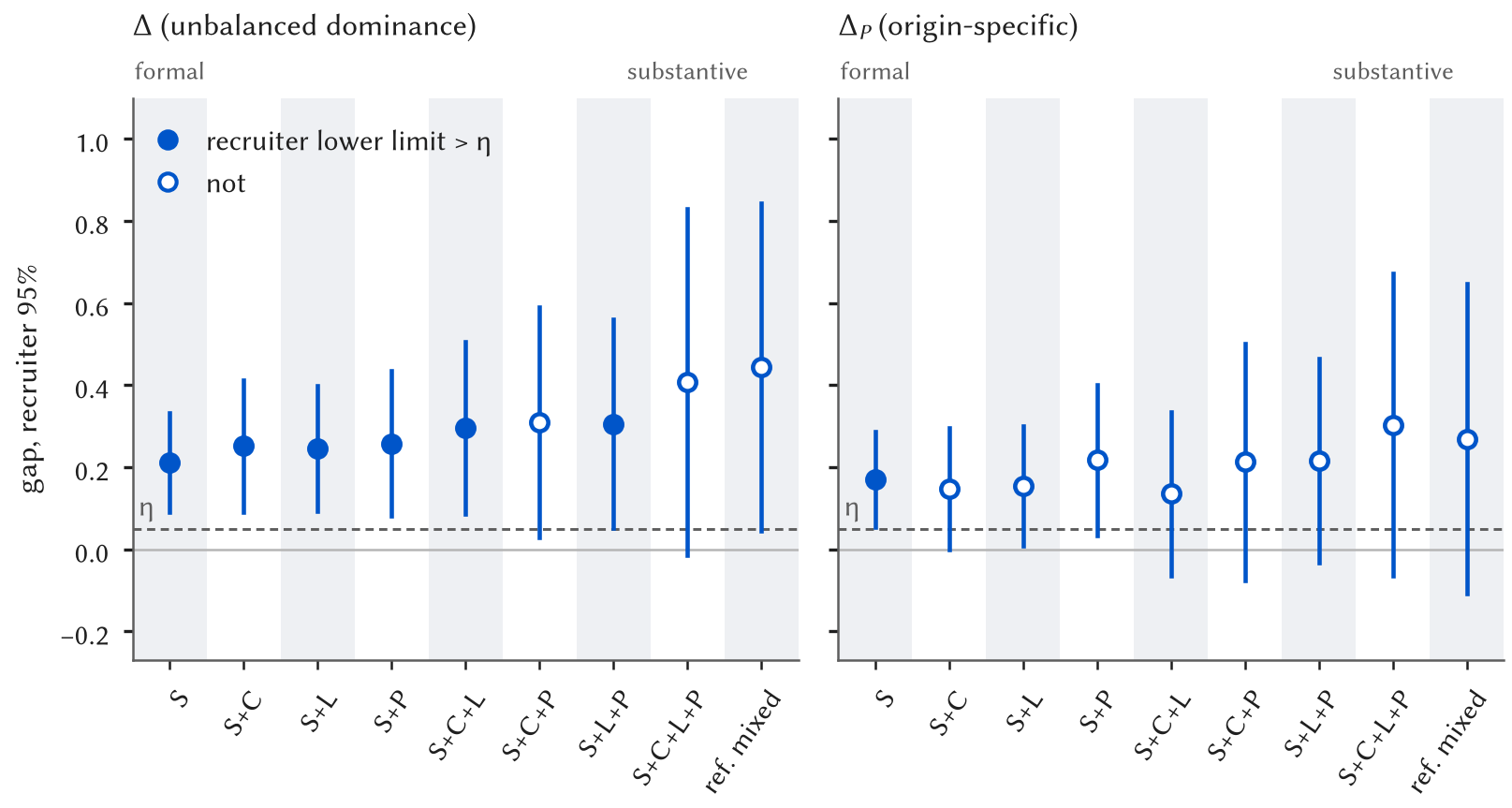}
\Description{Challenger's frontier for the survey. Two panels for Delta and Delta_P, with 9 sex-keeping ladder grids on the x-axis. Delta is declared under the recruiter rule at 6 of 9 grids, Delta_P only at the formal primary.}
\caption{Challenger's frontier for the survey (recruiter rule only). The 9 ladder grids on the $x$-axis keep sex as a circumstance and vary which of credential (C), language (L), and parenthood (P) are added to $F$. ``ref.\ mixed'' re-declares referral as mixed. Markers show the estimate with recruiter-clustered simultaneous 95\% intervals and $\eta = 0.05$ (dashed), and a filled marker means the recruiter lower limit exceeds $\eta$. Under the paper's two-level rule the deck lower limit must also exceed $\eta$, and on the finer grids the deck bootstrap is degenerate, so the two-level rule is stricter than this figure shows and does not apply uniformly across the ladder.}
\label{fig:frontier}
\end{figure*}

\paragraph{A pre-declared split and the pair-fixed frontier.} These two checks were run during development and are reported here for completeness. On one split fixed in advance with the registered seed, the pairs selected on half of the recruiters and estimated once on the other half give $\Delta = 0.208$ (lower limits 0.115 under recruiter and 0.141 under deck resampling) and $\Delta_P = 0.193$ (0.096 and 0.122), both declared, although a single split can be favourable, and across the 400 confirmations above $\Delta$ is declared in 76.5\% and $\Delta_P$ in 28.8\%. On the frontier restricted to the pairs that refine the formal pairs, so that finer grids add no pairs to the search, $\Delta$ is declared at all 9 declarations and $\Delta_P$ at 5, so the flips of Figure~\ref{fig:frontier} reflect the larger search as much as the re-declaration.

\paragraph{Estimates on the substantive grid.} The formal worldview yields 24 types (country, sex, and origin) with a median of 310.5 units in the smaller arm, while the substantive worldview yields 144 types with a median of 27 (range 11 to 196). The substantive estimates are 0.439 ($\Delta_{\mathrm{b}}$), 0.393 ($\Delta_{P,\mathrm{b}}$), 0.407 ($\Delta$), and 0.304 ($\Delta_P$), $D = 0.0135$, $\min\lambda = -0.389$ (Holm bottom set of 99 types), and $\min\bar{y}_0 = 0.190$ (133 types). Under recruiter resampling alone their lower limits are $-$0.03 ($\Delta_{\mathrm{b}}$), $-$0.07 ($\Delta_{P,\mathrm{b}}$), $-$0.01 ($\Delta$), and $-$0.06 ($\Delta_P$), but these types are not identified.

\paragraph{Origin gap at equal attributes (exploratory).} Before types are formed, natives are invited at a rate of 0.630 and migrants at 0.457 (Ukrainian) and 0.428 (another ethnic group), and relevant experience raises the invitation rate by 0.106 (95\% interval 0.092 to 0.119), by less for Ukrainian (0.075) than for native candidates (0.132). Within cells of vignettes that agree on country, arm, and every attribute other than origin, natives are invited 0.173 more often than migrants (recruiter-clustered bootstrap interval 0.143 to 0.204). The estimate weights by cell size over the 64 cells, holding 28\% of the vignettes, in which natives and migrants co-occur, which are the cells among the 88 with more than one origin of Appendix~\ref{app:inference} that contain natives. A linear probability model with fixed effects for these cells and for recruiters gives 0.159 (0.119 to 0.198, wild cluster bootstrap over the 24 decks). These cells pair natives only with migrants who hold a host-country credential and C2 proficiency. The gap is condemned under every worldview considered here. Whether relevant experience offsets it is the question the balanced gaps address.

Across arms within cells of equal attributes, untreated natives are invited 0.021 more often than treated migrants ($-$0.010 to 0.051, 40 cells, 20 of them positive), an interval that includes zero and reaches $\eta$, so the data neither establish nor exclude an average offset of the origin gap above by relevant experience.

\paragraph{Robustness.}\label{sec:robustness} At outcome thresholds of 7 and 9 the formal gap is 0.196 and 0.151. It is declared at 7 but inconclusive at 9, where the deck lower limit is 0.011, and with recruiter leniency removed it is 0.208 and declared. The origin-specific gap, not declared at the registered threshold, is declared at 7 (0.175) and with leniency removed (0.192). Occupation shares differ across the formal types of a country by at most 0.06. Verdicts depend on $\eta$ within the range considered. The unbalanced $\Delta$ is declared at $\eta = 0.03$ and $\eta = 0.05$ but inconclusive at $\eta = 0.10$, because the recruiter lower limit (0.091) falls below 0.10. The origin-specific $\Delta_P$ is declared at $\eta = 0.03$ (recruiter 0.054, deck 0.045) but not at 0.05 or 0.10. The balanced $\Delta_{P,\mathrm{b}}$ is declared at no threshold.

\paragraph{The challenger's re-declaration.} The formal reading of parenthood is legally contestable, because less favourable treatment of applicants with young children can amount to indirect sex discrimination where a provision, criterion, or practice produces it \cite{eudirective200654}, and Norway's equality law protects care responsibilities as such (\S 6 of the Equality and Anti-Discrimination Act). Partnership as agency raises a similar question, since some national laws, such as Romania's Labour Code (Art.~5), protect marital or family status. A challenger who declares parenthood mixed adds it to the types (48 instead of 24) and removes it from the balanced cells. The unbalanced gap rises from 0.212 to 0.258 and is still declared, the origin-specific gap, 0.217, is still not, and the balanced gaps, 0.418 and 0.393, are inconclusive under recruiter resampling and not identified across decks. The origin-specific balanced gap is the same comparison as the substantive grid's, Romanian men with a preschool child, native against Ukrainian, in the one cell they share. The unbalanced gaps have lower limits of 0.081 (recruiter) and 0.096 (deck) for $\Delta$ and 0.033 and $-$0.017 for $\Delta_P$. The balanced gaps have recruiter lower limits of $-$0.126 and $-$0.055, and their deck intervals collapse to the point estimate, because the selected types lie within single decks, so the deck bootstrap does not apply.

\FloatBarrier
\section{Census Data as an Observational Illustration}
\label{app:acs}

\paragraph{Data and declarations.} The sample comprises 222,171 adults aged 25 to 54 with at least a high-school diploma, living in 139,528 households, from the 2022 American Community Survey one-year public-use microdata for California and Texas \cite{census2023acs} (person files). Group-quarters records are excluded, and 20 foreign-born records with a US place of birth are dropped. The treatment is a bachelor's degree or higher, against a high-school diploma, some college, or an associate degree, and the outcome is employment. Origin is coded from nativity and, for the foreign-born, from place of birth, grouped as Mexico, other Americas, Asia, and Europe, Africa, and Oceania. It is the audited circumstance, and the context is state, age band, and sex, so that every comparison is made within sex. English ability and years since entry are ordered mixed covariates, which allows a tolerance of one step (a coarsening map), citizenship status is a nominal mixed covariate, and marital status is agency. Sampling weights are not used, so the intervals describe the sample rather than the populations of the two states, and household members are resampled together in the bootstrap. Employment reflects both the choices of people and the decisions of employers, so the census audits no single decision maker. Years since entry and citizenship are nested in origin (people born in the country have no year of entry and are citizens by birth), and almost all US-born people speak only English, so a null that kept these three covariates in its cells would never exchange US-born with foreign-born people. The permutation null therefore shuffles outcomes within cells of context, degree status, and marital status, and reads that origin and the characteristics that go with it have no effect. The contrasts are descriptive throughout. Marital status may partly follow a degree, so the balanced census gaps assume that it is fixed before the qualification.

\paragraph{Verdicts on the grids.} Under the formal worldview, English ability and marital status are agency and are balanced. Unbalanced, the formal gap is 0.026 ($-$0.033 to 0.084), below $\eta$. With English in the five levels of the survey question, the balanced gap is 0.035 ($-$0.095 to 0.164), between Mexican-born and European-, African-, and Oceanian-born men aged 25 to 34 in Texas, inconclusive with a detectable gap of 0.21. The formal declaration balances English in the two levels of the Census Bureau's definition of limited proficiency, a choice made after the five-level version had been found not identified under an earlier rule without a minimum cell size (Appendix~\ref{app:deviations}). Under the current rule no shared cell of either version rests on a single household. With English in two levels, the balanced gap is 0.055 ($-$0.041 to 0.151), inconclusive with a detectable gap of 0.17. It can exceed the unbalanced gap because it compares the two types at a common mix of English ability and marital status rather than at each type's own mix, and it rests on the shared cells only, hence its wide interval. No balanced gap is declared on any grid, and years since entry and citizenship cannot be balanced between the US-born and the foreign-born because they are nested in origin. With agreement required on years since entry alone, at tolerances in exact years from 19 to 0, the unbalanced gap rises from 0.18 to about 0.63 and the share of people covered falls from 99.9\% to 87\%. Requiring agreement on English ability, years since entry, and citizenship together reaches 0.631, close to the 0.625 of years since entry alone at tolerance 0, because citizenship and years since entry are nested in origin and English ability is nearly so, and the three therefore constrain the comparison in almost the same way. The pairs behind the larger gaps compare people who differ in English ability or time since arrival as well as, or instead of, in origin, so they are not evidence of dominance by origin as such. A challenger who declares the context as state and sex, so that age is no longer part of the context, obtains an unbalanced gap of $-$0.007 ($-$0.041 to 0.026). The upper limits of all 80 pairs lie below $\eta$, the largest at 0.0499, so the data rule out a gap of practical size between any two origins of the same sex in a state, although each comparison now spans age groups with different employment rates.

\paragraph{Matching on years since entry.} Among the 56,170 foreign-born people, types defined by context, origin, English ability in three levels, and years since entry in bins of ten years (677 types, 355 eligible) are compared with and without years since entry also declared matched in exact years with a caliper of 2. The matching keeps 50.6\% of people and 351 eligible types, and the standardised difference in years between the arms, already small, falls from $-$0.018 to $-$0.004. Mexican-born people are 34.5\% of the discarded against 28.2\% of all, and people with limited English 15.9\% against 13.5\%, so the matched audit covers some of the most disadvantaged people least, an equity cost as well as a statistical one. The imbalance in marital status is 0.095 before and 0.104 after. With the matching recomputed in each of 1,000 household-bootstrap replicates, $\Delta$ is 0.666 (lower limit 0.134) without and 0.696 (0.064) with matching, and $\Delta_P$ is 0.408 ($-$0.035) and 0.441 ($-$0.158). The 0.666 clears $\eta$ and is declared under household-clustered inference, but as the selected pair differs in English ability or years since entry as well as in origin, it is not dominance by origin.

Before any types are formed, a degree raises employment by 0.102 overall, and the pooled contrast between untreated US-born and treated foreign-born people is negative ($-$0.064, household-clustered interval $-$0.069 to $-$0.059). The within-type imbalance of marital status between the degree arms is 0.109, and a single worst-off type is not identified even with 222,171 people (Holm bottom sets of 46 and 13 of 60 formal types).

\section{Code and Data Availability}
\label{app:repro}

The code, declarations, saved results, and data are available in a public repository \footnote{\url{https://github.com/irenevanblerck/circumstance-or-effort}}. The analyses are in seven Jupyter notebooks. One defines the audit and the shared tools, one creates the two synthetic data sets, and five that load the first reproduce every number in the paper, one each for the synthetic markets (Section~\ref{sec:synthetic}, Appendix~\ref{app:synthetic}, and Figure~\ref{fig:tolerance}), the survey (Section~\ref{sec:survey} and Appendix~\ref{app:moreresults}, including the tests of equal returns, the pooled contrast, the split-sample estimates, the shared-cell diagnostics, and the equal-qualification gap of Appendix~\ref{app:eqq}, whose census and synthetic parts are computed with the other two data sets), the robustness checks of the survey (Figure~\ref{fig:frontier}, the verdicts at other margins and outcome thresholds, and the checks of recruiter leniency and occupation balance), the census (Appendix~\ref{app:acs}, which downloads the census files on a first run if the extract is absent), and the simulations (power, size, and coverage of the decision rule, its sensitivity to deck-level dependence, and the check of the refinement lemma). Each notebook recomputes its results from the data and checks every value against its saved results file.

\end{document}